%% file: Photon_index_Eddington_ratio.tex
\documentclass[fleqn,usenatbib]{mnras}
\usepackage{anyfontsize}
\usepackage[T1]{fontenc}
\DeclareRobustCommand{\VAN}[3]{#2}
\let\VANthebibliography\thebibliography
\def\thebibliography{\DeclareRobustCommand{\VAN}[3]{##3}\VANthebibliography}

\usepackage{graphicx}	
\usepackage{amsmath}	

\usepackage{booktabs}
\usepackage{amssymb}	
\usepackage{bm}
\usepackage{color}
\usepackage[all]{hypcap}
\usepackage{hyperref}
\usepackage{longtable}
\usepackage{multicol}
\usepackage{multirow}
\usepackage{natbib}
\usepackage{flushend}
\usepackage{txfonts}
\usepackage[capitalize,nameinlink]{cleveref}

\usepackage{epstopdf}
\usepackage{float}
\usepackage{subcaption}
\usepackage{array}
\usepackage[table]{xcolor}
\usepackage{lineno} 

\newcommand{\nH}{N_{\rm H}}
\newcommand{\Gam}{\Gamma}
\newcommand{\eddr}{L/L_{\rm Edd}}
\newcommand{\leddr}{\log{L/L_{\rm Edd}}}
\newcommand{\msun}{{\rm M}_{\odot}}

\newcommand{\mbh}{M_{\rm BH}}

\title[Revisiting $\Gamma - L/L_{\text{Edd}}$ correlation in Seyfert 1 galaxies]{Revisiting $\Gamma - L/L_{\text{Edd}}$ correlation in Seyfert 1 galaxies: Implications for magnetically heated corona}

\author[K. Chaudhury et al.]{
Kishor Chaudhury,$^{1,2}$\thanks{E-mail: chaudhurykishor@gmail.com}
Meghamani Haldar,$^{2}$
Shubhrangshu Ghosh, $^{3,4}$ \thanks{E-mail: shubhrangshughosh.r@srmus.edu.in}
Varsha R. Chitnis,$^{5}$ \thanks{E-mail: vchitnis@tifr.res.in}
Biki Ram,$^{6}$
\newauthor
Rajat K. Dey,$^{2}$\thanks{E-mail: rkdey2007phy@nbu.ac.in}
and Tamal Sarkar$^{7}$
\\
$^{1}$ Department of Physics, Alipurduar University, Alipurduar, 736122, India\\$^{2}$ Department of Physics, University of North Bengal, Siliguri, Darjeeling, 734013, India\\
$^{3}$ Center for Astrophysics, Gravitation and Cosmology (CAGC), Shri Ramasamy Memorial (SRM) University Sikkim, 5th Mile Tadong, Gangtok, 737102, India\\
$^{4}$ Department of Physics, Shri Ramasamy Memorial (SRM) University Sikkim, 5th Mile Tadong, Gangtok, 737102, India \\
$^{5}$ Department of High Energy Physics, Tata Institute of Fundamental Research (TIFR), Mumbai, 400005, India\\
$^{6}$ Department of Astronomy, Astrophysics and Space Engineering (DAASE), Indian Institute of Technology (IIT) Indore, Khandwa Road, Simrol, Indore, 453552, India\\
$^{7}$ High Energy and Cosmic Ray Research Centre (HECRRC), University of North Bengal, Siliguri, Darjeeling, 734013, India
}

\pubyear{\the\year{}}

\begin{document}
\label{firstpage}
\pagerange{\pageref{firstpage}--\pageref{lastpage}}
\maketitle

\begin{abstract}
\noindent We present a systematic broad-band X-ray spectral study (0.3--20\,keV) of 12 Seyfert~1 galaxies observed with the Soft X-ray Telescope (SXT; 0.3--8\,keV) and the Large Area X-ray Proportional Counter (LAXPC; 3--80\,keV) aboard \textit{AstroSat} during 2016--2019. The sample comprises of four narrow-line Seyfert~1 (NLS1) galaxies and eight broad-line Seyfert~1/1.5 (BLS~1/1.5) galaxies from the \textit{Swift}-BAT 70-month catalogue. We primarily aim to investigate the relationship between coronal properties and accretion parameters, particularly the X-ray photon index ($\Gamma$) and Eddington ratio ($\lambda_{\rm Edd}$). Joint SXT--LAXPC spectra were fitted in the 0.3--20\,keV band using physically motivated models incorporating a primary continuum, soft X-ray excess, thermal Comptonization (\texttt{nthcomp}), and self-consistent reflection (\texttt{xillver}). We perform nested $F$-tests which favour the reflection model ($p<0.05$) for most sources. The derived photon indices span $\Gamma \approx 1.64$--$2.12$ (using the reflection model), while Eddington ratios range from $\lambda_{\rm Edd}\sim0.008$ to $0.628$. Using skewed weighted-bootstrap and D'Agostini asymmetric maximum-likelihood regression analyses, we find no statistically significant correlations between $\Gamma$ and $\eddr$, $L_{2-10}$, or $\mbh$ ($p_{\rm value}\gtrsim0.53$) in contrast to the significant positive correlations reported for more
homogeneous hard X-ray-selected AGN samples. Notably, despite reaching $\eddr\sim0.628$, our NLS1 sources remarkably display relatively flat spectra ($\Gamma\sim1.6$--$2.0$), overlapping with the low-Eddington BLS1 population, plausibly suggesting additional coronal heating mechanism (beyond accretion rate alone), perhaps involving magnetic energy dissipation and transport. The inferred intrinsic scatter is $\sigma_{\rm int}\simeq0.084$\,dex. Coronal optical depths ($\tau\simeq2.9$--$5.03$) are consistent with \textit{NuSTAR} measurements, while no significant coronal-temperature--$\lambda_{\rm Edd}$ trend is detected, likely owing to the limited 20\,keV bandpass.
\end{abstract}




\section{Introduction}
\label{sec:intro}

Seyfert-1 galaxies are a subclass of Active Galactic Nuclei (AGN) and are among the most luminous and energetically extreme objects in the Universe. These are powered by the accretion of matter onto central supermassive black holes (SMBHs) with masses ($M_{\rm BH}$) ranging from $10^6$ to $10^8$ $\msun$ \citep{Peterson2004, Ho2008}. The primary X-ray emission of the Seyfert 1 galaxies is presumed to originate within a few gravitational radii ($\sim3-10\,R_{\rm g}$, where $R_{\rm g}=\frac{GM_{\rm BH}}{c^{2}}$) of the SMBH, arising from inverse-Compton (IC) upscattering of thermal ultraviolet/optical seed photons emitted by the optically thick, geometrically thin accretion disc \citep{Shakura1973} by a hot electron plasma called the "corona" \citep{Haardt1991, Haardt1993, Zdziarski2000}; a fraction of the coronal radiation is intercepted and reprocessed by the disc.

This up-scattered continuum is well described, over a limited bandpass, by a power law of the photon index $\Gamma$ ($F_E \propto E^{-\Gamma+1}\,e^{-E/E_{\rm cut}}$), where E is the photon energy and a high-energy cutoff $E_{\rm cut}$ set by the electron temperature $kT{\rm e}$ of the corona ($E_{\rm cut} \sim2-3\, kT_{\rm e}$) \citep{Petrucci2001}. The photon index directly reflects the corona's physical state and its coupling to the accretion flow. Typically, Seyfert galaxies exhibit $\Gamma \approx 1.5$--$2.5$ in the 2--10\,keV band, with an average near $\Gamma \approx 1.9$ \citep{Nandra1994,Page2005}. Narrow-Line Seyfert~1 (NLS1) galaxies, characterized by optical H$\beta$ line widths $\mathrm{FWHM} (\mathrm{H}\beta) < 2000$\,km\,s$^{-1}$, small [O\,{\sc iii}]/H$\beta$ flux ratios \citep{Osterbrock1985}, and rapid X-ray variability, systematically show steeper spectra ($\Gamma \gtrsim 2.0$) compared to broad-line region AGN (BLR) \citep{Boller1996, Brandt1997}. This spectral difference between NLS1 and BLR is widely interpreted as a manifestation of their higher mass-normalized accretion rates (Eddington ratios) and comparatively lower SMBH masses \citep{Grupe2004,Mineshige2000}.

This reprocessing produces the Compton-reflection features in X-ray bands, which typically peak at energies around 20-30 keV, and the fluorescent Fe $\rm K_{\alpha}$ emission line near 6.4 keV \citep[e.g.][]{George1991, Matt1991, Fabian2010}. Consequently, the physical conditions within the corona, and hence the properties of the emergent X-ray continuum, are expected to depend on the fundamental parameters governing the accretion flow, particularly the mass of SMBH and the accretion rate. The latter is commonly expressed in dimensionless form through the Eddington ratio, $\lambda_{\rm Edd}=L/L_{\rm Edd}$. Theoretical disc–corona models predict that variations in the accretion rate can modify the energy balance between the disc and the corona and thereby influence the shape of the X-ray spectrum \citep{Haardt1991, Haardt1993, Cao2009}.

Observationally, establishing such a connection is challenging because it requires reliable measurements of $M_{\rm BH}$ and $L_{\rm bol}$, along with consistently derived X-ray spectral parameters. Studies based on sufficiently large AGN samples have reported a statistically significant relationship between the X-ray photon index, $\Gamma$, and the Eddington ratio, suggesting that the accretion rate plays an important role in determining the physical conditions of the corona \citep{Shemmer2006, Shemmer2008, Brightman2013}. These results provide an observational basis for investigating the relationship between the global accretion properties of AGNs and the physical state of their X-ray emitting coronae.

The connection between the coronal spectral shape and the accretion rate provides a powerful observational constraint on disc--corona coupling models.  In the Comptonization picture \citep{Sunyaev1980}, the photon index relates to the electron temperature $T_e$ and optical depth $\tau$ of the corona through the Compton parameter $y = 4\tau(kT_e/m_ec^2)(1+\tau)$.  When the accretion rate rises, the accretion disc becomes hotter and brighter, flooding the corona with soft seed photons, efficiently cooling the coronal electrons and reducing $y$, thereby steepening $\Gamma$ \citep{Haardt1993, Zdziarski1996}. This physical picture predicts a positive $\Gamma$--$\eddr$ correlation, which has been observed across diverse AGN samples \citep{Wang2004, Grupe2004, Shemmer2008, Risaliti2009, Brightman2013, Trakhtenbrot2017}.

Early studies restricted to soft X-ray ($0.5-10$ keV) data and to specific classes of objects such as NLS1 galaxies suggested a correlation between $\Gamma$ and $L/L_{\rm Edd}$ \citep{Pounds1995, Brandt1997, Brandt1998, Porquet2004, Wang2004, Bian2003}, but the limited range of luminosities and black hole masses probed left open the possibility that the trend was, in fact, driven by $L_{\rm AGN}$ (or $M_{\rm BH}$) rather than by $L/L_{\rm Edd}$ itself. Subsequent works covering a wider range of luminosity and redshift \citep{Shemmer2006, Shemmer2008, Risaliti2009, Brightman2013, Fanali2013} established a statistically robust, positive $\Gamma-L/L_{\rm Edd}$ correlation, confirming $L/L_{\rm Edd}$ as the principal driver; this relation persists even for local Compton-thick AGN \citep{Brightman2016}, and individual sources show a similar trend of steepening spectrum with increasing flux \citep{Magdziarz1998, Zdziarski2003, Sobolewska2009}.

The selected hard X-ray (\textit{Swift}/BAT) AGN sources are crucial for this study because they are largely free from the selection bias caused by obscuration that affects AGNs selected via soft X-rays. Early attempts using \textit{Swift}/BAT data found large scatter and no significant correlation because of small sample sizes \citep{Winter2009, Winter2009a}, but larger BAT-selected samples subsequently revealed significant, if sometimes weak, $\Gamma-L/L_{\rm Edd}$ correlations \citep{Winter2012, Kawamuro2016, Trakhtenbrot2017}. The proposed physical explanations for the relation invoke an increase of UV/optical seed-photon flux with increasing $\lambda_{\rm Edd}$, which cools the corona more efficiently and softens (steepens) the X-ray spectrum, as well as instabilities in two-phase disc-corona accretion flows \citep{Yang2015, Kawamuro2016}.

\input{tab_obslog}

The empirical $\Gamma$--$\eddr$ relation has been studied so far primarily with \textit{ASCA}, \textit{XMM-Newton}, and \textit{NuSTAR} data.  The Indian Space Research Organisation's multi-wavelength space observatory \textit{AstroSat} \citep{Singh2014, Agrawal2006}, operational since 2015~September, provides a unique combination of simultaneous soft (SXT: 0.3--8\,keV) and hard (LAXPC: 3--80\,keV) X-ray coverage with adequate effective area and energy resolution to constrain spectral curvature, soft excess, and Fe\,K$\alpha$ features simultaneously. The 0.5--20\,keV baseline accessible through SXT+LAXPC is particularly well-suited for measuring $\Gamma$ free from confusion with the soft excess (constrained below $\sim$2\,keV by SXT) and for detecting reflection-induced spectral hardening above $\sim$6\,keV.

In this paper, we present a systematic broadband spectral analysis of 12 AGNs spanning NLS1, Sy1, and Sy1.5 classes, observed with \textit{AstroSat} SXT and LAXPC. Our primary goal is to investigate the $\Gamma$--$\eddr$ relationship within a homogeneously analysed sample using a consistent spectral model hierarchy, and to compare our results with previous studies.  We also discuss the coronal properties (temperature, optical depth, and reflection) in the context of the accretion state.

This paper is organised as follows: Section~\ref{sec:obs} describes the \textit{AstroSat} observations and data reduction procedures. Section~\ref{sec:spec} presents the spectral modelling strategy. Section~\ref{sec:results} gives the spectral parameters and derived accretion properties.  Section~\ref{sec:pho_ledd} presents the $\Gamma$--$\eddr$ correlation analysis.  We discuss the physical interpretation in Section~\ref{sec:discussion} and summarise our conclusions in Section~\ref{sec:sum_con}. Throughout, we adopt $H_0 = 70$\,km\,s$^{-1}$\,Mpc$^{-1}$, $\Omega_\mathrm{m} = 0.3$, and $\Omega_\Lambda = 0.7$.  Errors are quoted at the 90\% confidence level ($\Delta\chi^2 = 2.71$ for one parameter of interest) unless stated otherwise.

\section{Observations and Data Reduction}
\label{sec:obs}

\subsection{Sample Selection}
\label{sec:sample}

We initially selected a parent sample of 30 Seyfert 1 galaxies from the \textit{Swift}/BAT 70-month X-ray catalogue \citep{Baumgartner2013, Ricci2017} for which black-hole mass estimates were available in the literature. We subsequently examined the availability of reliable black-hole mass measurements, primarily obtained through optical reverberation mapping (RM) and, where available, other direct measurement methods, to enable the estimation of the Eddington ratio, $\eddr$.

\input{tab_baseline.tex}

We then searched the \textit{AstroSat} archive (ASTROBROWSE\footnote{\url{https://astrobrowse.issdc.gov.in}}) for sources with publicly available SXT and LAXPC observations. The selection was based on three criteria: (i) simultaneous SXT and LAXPC observations with overlapping good-time intervals (GTIs), providing higher-quality hard X-ray spectra with \textit{AstroSat/LAXPC}; (ii) more than 2000 background-subtracted net counts in SXT to constrain the soft X-ray continuum and any potential soft-excess component reliably; and (iii) reliable black-hole mass estimates, primarily from optical RM, suitable for calculating $\eddr$.

Applying these criteria, we identified 12 AGNs observed with both SXT and LAXPC aboard \textit{AstroSat} during 2016--2019. The sample comprises four narrow-line Seyfert 1 galaxies (NLS1s; Mrk\,110, Mrk\,335, NGC\,4748, and RE\,J1034+396), four Seyfert 1 galaxies (Sy1s; NGC\,5548, NGC\,4593, and Mrk\,509, NGC\,3516), and four Seyfert 1.5 galaxies (Sy1.5s; IC\,4329A, NGC\,4151, NGC\,1566, and NGC\,6814), following the classification scheme of \citet{Osterbrock1981}. The final sample spans a redshift range of $z=0.003$--$0.042$ and a black-hole mass range of $\log(\mbh/\msun)=6.4$--$8.2$.

\input{tab_reflection.tex}

The observational details of the selected AGNs, including observation identifiers, dates, and background-subtracted net count rates in the SXT (0.3--7\,keV) and LAXPC (3--20\,keV) bands, are presented in Table~\ref{tab_obslog}. The table also lists the galactic hydrogen column densities, $N_{\rm H}$, adopted from the LAB survey \citep{Kalberla2005}, and the redshifts obtained from the NASA/IPAC Extragalactic Database (NED).

\subsection{\textit{Astro}Sat Observations}
\textit{Astro}Sat, India's first dedicated multi-wavelength space observatory, was launched on September 28, 2015 \citep{Agrawal2006, Singh2014}. It has four key instruments that cover optical-UV to hard X-ray energies. These are the Soft X-ray Telescope (SXT), a grazing-incidence X-ray telescope operating in 0.3--8\,keV with an effective area of $\sim 128\,\rm cm^2$ at 1.5\,keV and energy resolution $\sim 80$\,eV at 1.5\,keV \citep{Singh2016, Singh2017}; the Large Area X-ray Proportional Counter (LAXPC), a non-focusing detector array covering 3--80\,keV with a combined effective area of $\sim 6000\,\rm cm^2$ at 15\,keV and moderate energy resolution \citep{Yadav2016, Antia2017, Agrawal2017}; the Ultra-Violet Imaging Telescope (UVIT), providing simultaneous far-UV (FUV) and near-UV (NUV) photometry/spectroscopy \citep{Tandon2017}; and the Cadmium Zinc Telluride Imager (CZTI), a hard X-ray coded-aperture imager covering 10--150\,keV \citep{Rao2017}.

\subsubsection{SXT Data Reduction}
\label{sec:sxt}

The SXT~\citep{Singh2016, Singh2017} is a Wolter-type$\sim$I grazing incidence focusing telescope operating in the 0.3--8\,keV band with an energy resolution of $\sim$150\,eV at 6\,keV. Level-1 SXT data were processed using the standard pipeline \texttt{AS1SXTLevel2-1.4b} (released 2019 January 03) provided by the SXT Payload Operations Centre (POC)\footnote{\url{https://www.tifr.res.in/~astrosat_sxt/sxtpipeline.html}}. The orbit-wise level-2 SXT data were downloaded from the \textit{AstroSat} archive. The level-2 data contain cleaned event files, and individual orbit cleaned event files were merged with \texttt{SXTMerger.jl}\footnote{\url{https://github.com/gulabd/SXTMerger.jl}}\,\footnote{\url{http://astrosat-ssc.iucaa.in/uploads/sxt/SXT_thread_analysis_PDFs/SXT_Merge_event_file.md.html}} tool. Source spectra were extracted from the SXT merged cleaned event files filtered with a circular region of radius $10'$ centred on the source using \textsc{xselect}~v2.4k. We use an ancillary response file (ARF;\texttt{sxt\_pc\_excl01\_v03.arf}), together with the standard redistribution matrix file (\texttt{sxt\_pc\_mat\_g0to12.rmf}), which are compatible with \textsc {XSPEC (v12.11.1)}. We use the blank-sky background spectral file \texttt{SkyBkg\_comb\_EL3p5\_Cl\_Rd16p0\_v01.pha} provided by the SXT team\footnote{\url{https://www.tifr.res.in/astrosat_sxt/dataanalysis.html}}. Spectra were grouped to a minimum of 20 counts per bin using \textsc{GRPPHA (v3.1.0)}, and a systematic error of $2\%$ was added in quadrature to all spectral bins as recommended by the SXT team.  We used the energy range 0.3--7.0\,keV for spectral fitting to avoid calibration uncertainties at the lowest and highest energies.

\input{tab_comptonization.tex}

\subsubsection{LAXPC Data Reduction}
\label{sec:laxpc}

The LAXPC~\citep{Yadav2016,Antia2017} consists of three proportional counter units (LXP10, LXP20, LXP30) with a combined effective area of $\sim$2000\,cm$^2$ in 5-20\,keV and operates in the 3--80\,keV band per detector. Owing to gain calibration issues, only the LXP20 unit was used for spectral extraction in this study. Level-1 data were processed with the \textsc{laxpc}soft software package (version 3.4.4; 2019)\footnote{\url{http://www.rri.res.in/~rripoc/LAXPC/LaxpcSoft.html}}. The light curve and spectrum were extracted for the single-photon-counting mode top layer level1 (L1) event analysis (EA) mode data files using the laxpcl1 tool. The appropriate background spectra were generated by matching the corresponding blank-sky/background model to the gain and orbit of each observation using the backshiftv3 tool. It is also used to identify the response files. The spectra from LXP20 were grouped at a minimum of 20 counts in each energy bin using \textsc{GRPPHA (v3.1.0)}. We used the energy range 3.0--20.0\,keV for spectral fitting; the upper limit of 20\,keV reflects the poor sensitivity of LXP20 above this energy for faint Seyfert sources in our sample.

\section{Spectral Analysis}
\label{sec:spec}

The \texttt{SXT} and \texttt{LAXPC} spectra of each source were fitted jointly in \textsc{XSPEC (v12.11.1)} \citep{Arnaud1996}. We included a cross-normalization constant ($C_{\rm SXT/LAXPC}$) in all joint fits to account for cross-calibration uncertainties between the two instruments, possible differences in their effective exposure intervals, and flux variations arising from non-simultaneous data collection. At the time of joint fitting of the spectra, the SXT normalisation was fixed at unity, and the LAXPC normalisation was allowed to vary freely. The LAXPC cross-normalisation values were typically found to lie in the range 0.65--1.33 for all sources (see Tables~\ref{tab:baseline} to \ref{tab:comptonization}), consistent with the nominal calibration.

\begin{figure}
\centering
\includegraphics[width=\linewidth]{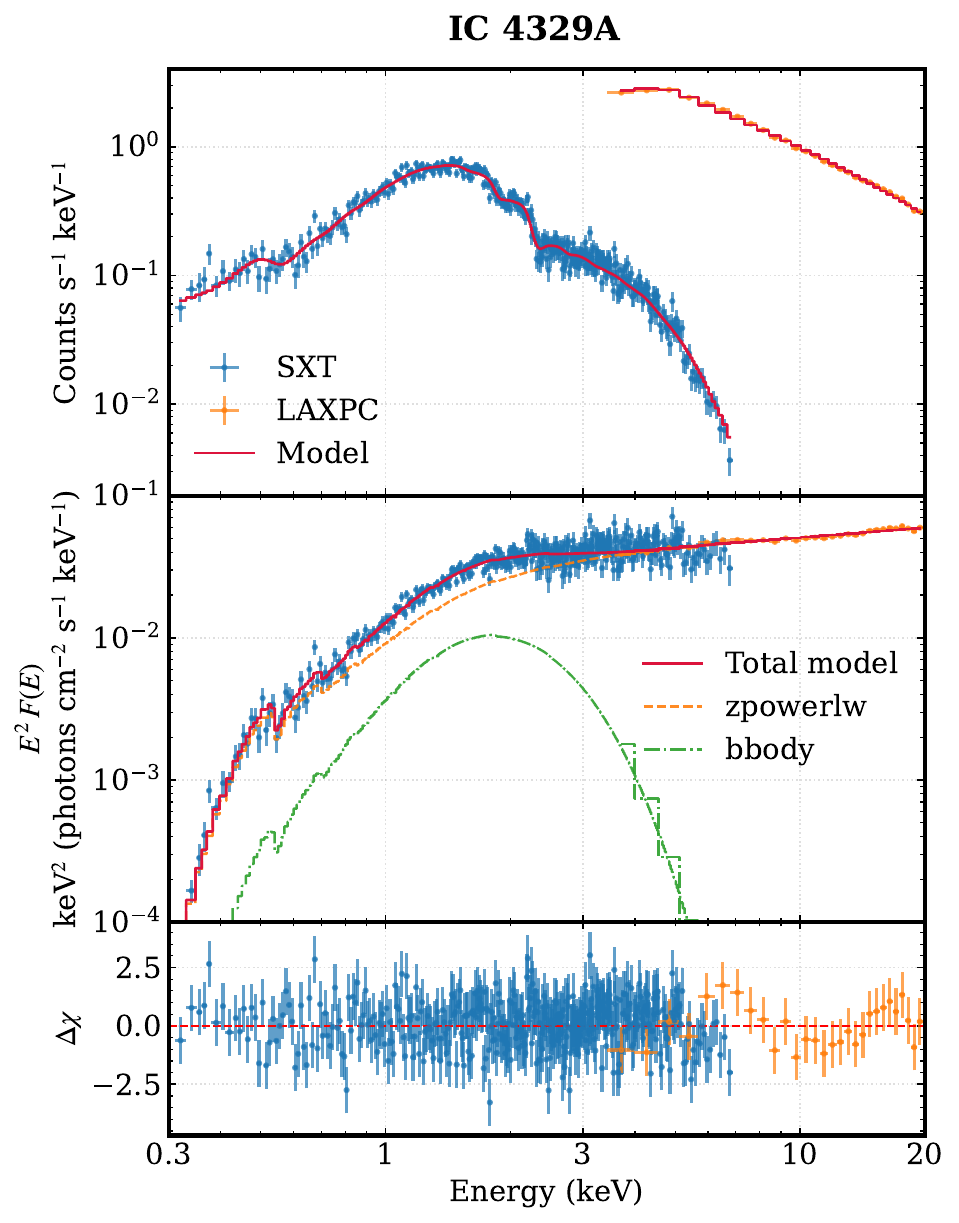}
\caption{Best-fitting joint SXT (0.3--7.0~keV) and LAXPC (3--20~keV) broadband X-ray spectra of IC\,4329A, fitted with the \texttt{cons$\times$TBabs$\times$zTBabs$\times$zxipcf$\times$(zpowerlaw+bbody)} model. From top to bottom, the panels show: (i) the observed spectra and the total best-fitting model, with blue and orange crosses representing the SXT and LAXPC data, respectively, and the solid red curve denoting the total model; (ii) the spectral energy distribution ($\nu f_{\nu}$), showing the total model (solid red), \texttt{zpowerlaw} component (dashed orange) and \texttt{bbody} component (dashed green); and (iii) the normalized residuals, $\Delta\chi = (D-M)/\sigma$, where $D$ is the observed data, $M$ is the model prediction and $\sigma$ is the corresponding measurement uncertainty.}
\label{fig:base_spec}
\end{figure}

\noindent We set photoionisation cross-sections to \texttt{vern} \citep{Verner1996}, solar abundances to \texttt{wilm}, and the galactic absorption was modelled using \texttt{TBabs} \citep{Wilms2000}. galactic column densities $\nH^\mathrm{Gal}$ were fixed at values obtained from the HI4PI survey \citep{HI4PI2016}. Intrinsic absorption was modelled with an additional \texttt{zTBabs} component at the source redshift, with $\nH^\mathrm{int}$ left free.
\noindent An individual fit for each spectrum of each source was done. In addition to that, we jointly fitted the \texttt{SXT} and \texttt{LXP20} spectra in the 0.3--20\,keV energy bands with three physically motivated continuum models. These models share a common absorption treatment, \texttt{TBabs\,$\times$\,zTBabs\,$\times$\,zxipcf}, accounting for galactic absorption, absorption intrinsic to the source, and (where required) a partial-covering, ionised absorber.

\noindent We use {\small \texttt{cons$\times$TBabs$\times$zTBabs$\times$zxipcf$\times$(zpowerlaw+bbody)}} as a baseline model that characterises the hard X-ray continuum together with a single temperature blackbody to account for the soft excess seen below $\sim$ 2 keV. We added another reflection component, i.e., \texttt{xillver} \citep{Garcia2014}, to model Compton reflection from the inner accretion disc/torus. In the reflection modelling, the iron abundance ($A_{\rm Fe}$), inclination angle ($\theta$), ionisation parameter ($\log\xi$), and reflection fraction ($R_{\rm f}$) were fixed to physically motivated values: $A_{\rm Fe}=1$ (solar), $\theta=30^\circ$ for Sy1 and NLS1 sources and $\theta=45^\circ$ for Sy1.5 sources, $\log\xi=0$, and $R_{\rm f}=-1$. The choice of $\log\xi=0$ corresponds to neutral reflection, which is adequate for describing the narrow Fe K$\alpha$ emission commonly observed in Seyfert galaxies. The reflection fraction was fixed at $R_{\rm f}=-1$, corresponding to a pure reflection spectrum illuminated isotropically by the primary continuum \citep{Dauser2016}. In the 0.3-20 keV SXT+LAXPC bandpass, the Compton reflection hump, which provides the strongest constraint on $R_{\rm f}$, is only partially sampled because it peaks at energies of $\sim20$-30 keV \citep{George1991}. Consequently, $R_{\rm f}$ is strongly degenerate with $A_{\rm Fe}$, $\theta$, $\Gamma$, and $E_{\rm cut}$, and allowing these parameters to vary simultaneously leads to unconstrained solutions without a statistically significant improvement in fit quality.

\begin{figure}
\centering
\includegraphics[width=\linewidth]{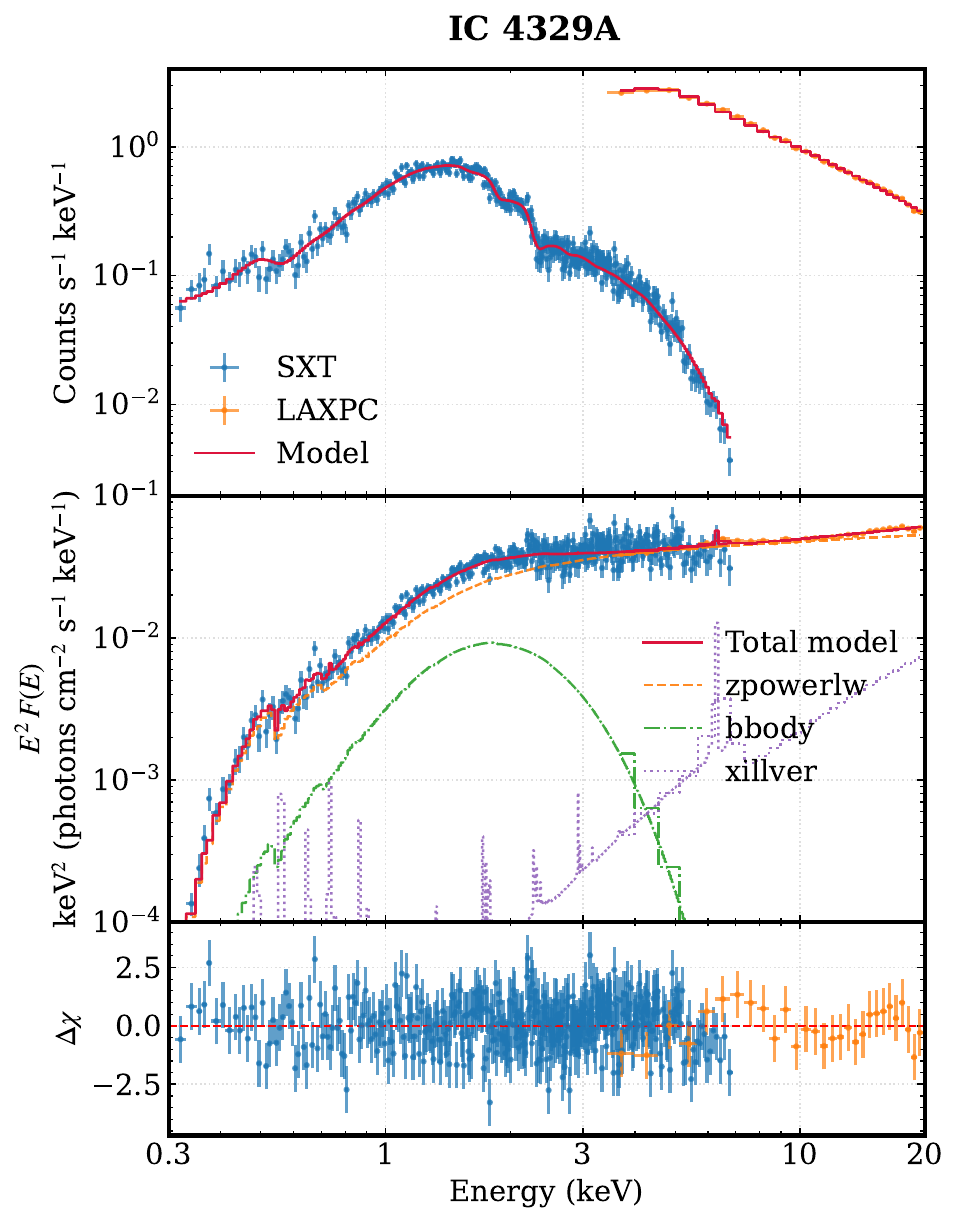}
\caption{Best-fitting joint SXT (0.3--7.0~keV) and LAXPC (3--20~keV) broadband X-ray spectra of IC\,4329A, fitted with the \texttt{cons$\times$TBabs$\times$zTBabs$\times$zxipcf$\times$(zpowerlaw+bbody+xillver)} model. From top to bottom, the panels show: (i) the observed spectra, with blue and orange crosses representing the SXT and LAXPC data, respectively, and the solid red curve denoting the total best-fitting model; (ii) the spectral energy distribution ($\nu f_{\nu}$), showing the total model (solid red), \texttt{zpowerlaw} component (dashed orange), \texttt{bbody} component (dashed green) and \texttt{xillver} component (dashed violet); and (iii) the normalized residuals, $\Delta\chi = (D-M)/\sigma$, where $D$ is the observed data, $M$ is the model prediction and $\sigma$ is the corresponding measurement uncertainty.}
\label{fig:refl_spec}
\end{figure}

Since the primary goal of reflection modelling is to derive robust constraints on the high-energy cutoff ($E_{\rm cut}$), which serves as a direct diagnostic of the coronal electron temperature (Section~\ref{sec:coronal_prop}), $E_{\rm cut}$ was left free. To assess the impact of the assumed inclination, we repeated the fits using $\theta=30^\circ$ and $\theta=60^\circ$ for all sources. The resulting changes in the fit statistic were negligible ($\Delta\chi^2 \leq 3$), and the best-fit photon index remained unchanged within its statistical uncertainties. We therefore conclude that the inferred continuum parameters, particularly $\Gamma$ and $E_{\rm cut}$, are insensitive to reasonable variations in the assumed viewing geometry. Furthermore, the normalisation of the reflection component is weakly constrained, indicating that the data do not strongly require variations in the reflection strength. In these circumstances, fixing $R_{\rm f}$ avoids introducing additional degeneracies while preserving reliable constraints on the continuum and coronal parameters.

Later, we replace the phenomenological power law with the physically motivated \texttt{nthcomp} \citep{Zdziarski1996}, a thermal Comptonization model. This continuum model is parameterised by the photon index $\Gamma$, seed-photon temperature $kT_{\rm seed}$, and coronal electron temperature $kT_{\rm e}$. In the Comptonization fits, we set the seed-photon spectrum to \texttt{inp\_type=0}. The seed photon temperature was tied to $kT_{\rm bb}$, assuming that both components are tracing the same underlying soft thermal photon population physically. It is also considered that the corona intercepts a fraction of the disc's soft photons and Compton up-scatters them into the \texttt{nthcomp} continuum, while the remainder escapes directly and is seen as the observed soft excess (\texttt{bbody}).

\begin{figure}
\centering
\includegraphics[width=\linewidth]{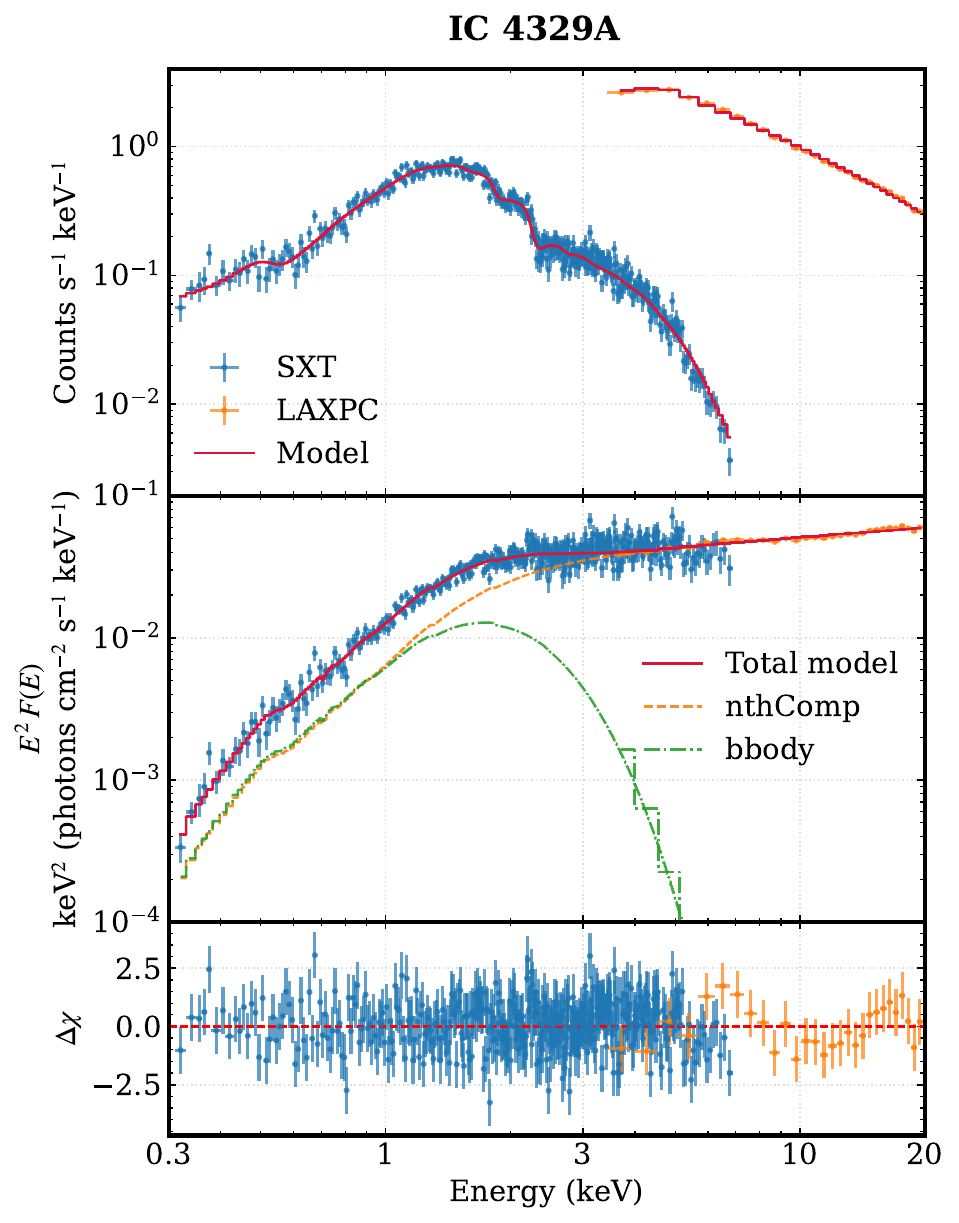}
\caption{Best-fitting joint SXT (0.3--7.0~keV) and LAXPC (3--20~keV) broadband X-ray spectra of IC\,4329A, fitted with the \texttt{cons$\times$TBabs$\times$zTBabs$\times$zxipcf$\times$(nthComp+bbody)} model. From top to bottom, the panels show: (i) the observed spectra, with blue and orange crosses representing the SXT and LAXPC data, respectively, and the solid red curve denoting the total best-fitting model; (ii) the spectral energy distribution ($\nu f_{\nu}$), showing the total model (solid red), \texttt{nthComp} component (dashed orange) and \texttt{bbody} component (dashed green); and (iii) the normalized residuals, $\Delta\chi = (D-M)/\sigma$, where $D$ is the observed data, $M$ is the model prediction and $\sigma$ is the corresponding measurement uncertainty.}
\label{fig:comp_spec}
\end{figure}

Tying $kT_{\rm seed}=kT_{\rm bb}$ enforces this physical consistency and removes a near-total degeneracy between two otherwise poorly-separated soft temperatures given the SXT bandpass (0.3--7\,keV); we verified that untying the two temperatures for our two highest signal-to-noise sources (Mrk~509, IC\,4329A) does not significantly improve the fit ($\Delta\chi^2<1$ for 1 additional parameter in both cases) and leaves $\Gamma$ unchanged within its quoted uncertainty, supporting the tied treatment adopted for the full sample. The best-fit parameters for baseline, reflection, and Comptonization models are listed in Tables~\ref {tab:baseline}, ~\ref{tab:reflection}, and ~\ref{tab:comptonization} respectively. The jointly best-fitted spectra for all the sources are shown in Figures~\ref{fig:base_spec}~(baseline), 
~\ref{fig:refl_spec}~(reflection), and 
~\ref{fig:comp_spec}~(Comptonization).

\subsection{Model selection}
\label{sec:modelselection}

We observed that the reflection model contains two more free parameters than the baseline model ($E_{\rm cut}$ and $N_{\rm xillver}$). The necessity of this added complexity cannot be justified solely by a lower $\chi^2$ value. Therefore, for each source, we compared the fits of the baseline and reflection models using a nested $F$-test (Table \ref{tab_modelcomparison}). The reflection model was deemed necessary at the $p<0.05$ significance level to ensure robust statistical significance. Values of $p<0.0001$ were obtained for Mrk\,110, NGC\,4748, NGC\,4593, Mrk\,509, NGC\,4151, NGC\,1566, and NGC\,6814 (7 out of a total of 12 sources), and the model was not significantly rejected for any of the sources. Furthermore, the mean reduced chi-square ($\chi^2$) value for the entire sample was lowest for the reflection model (1.230, compared to 1.329 for the baseline model and 1.373 for the Comptonization model).

The reflection model yields the most plausible and accurate results for most sources. Moreover, it is the only model that clearly distinguishes the direct coronal continuum from the Compton-reflection curvature. This distinction is crucial, as the reflection-induced curvature could otherwise have a misleading effect on our measurement of $\Gamma$. For these reasons, in the subsequent part of the paper, we have adopted the values obtained from the reflection model (Table~\ref{tab:reflection}) for $\Gamma$ and $L_{2-10}$ as our primary or fiducial results. Additionally, we used the baseline and Comptonization models for cross-checking purposes. Finally, we clearly point out where differences among these models arise for sources such as IC 4329A and NGC 4151. For these specific sources, a high-energy cutoff and strong reflection are required across all parameterisations (Tables \ref{tab:baseline}, \ref{tab:reflection}, and \ref{tab:comptonization}).

\begin{table}
  \centering
  \caption{Nested $F$-test comparison of the reflection model against the baseline model. $\Delta\chi^2$ and $\Delta(\rm dof)$ are the baseline-minus-reflection differences in $\chi^2$ and degrees of freedom (approximately equal to the number of additional free parameters in the reflection model); $p$ is the corresponding $F$-test significance.}
\label{tab_modelcomparison}
\small
  \begin{tabular}{l c c c l}
\toprule
Source & $\Delta\chi^2$ & $\Delta$dof & $p$ & Verdict \\
\midrule
Mrk\,110  & 55 & $2$ & $<10^{-4}$ & reflection required \\
RE\,J1034+396 & 0 & $2$ & $\approx1$ & not required \\
NGC\,4748 & 59 & $2$ & $<10^{-4}$ & reflection required \\
Mrk\,335  & 5  & $2$ & $\approx1$ & not required \\
Mrk\,509  & 32 & 2 & $<10^{-4}$ & reflection required \\
NGC\,4593 & 66  & $2$ & $<10^{-4}$ & reflection required \\
NGC\,5548 & 12 & $2$ & 0.011 & reflection favoured \\
NGC \,3516 & 15 & 2 & 0.001 & reflection required \\
IC\,4329A & 7  & 2 & 0.037 & reflection favoured \\
NGC\,1566 & 39 & 3 & $<10^{-4}$ & reflection required \\
NGC\,6814 & 74 & 2 & $<10^{-4}$ & reflection required \\
NGC\,4151 & 32 & 2 & $<10^{-4}$ & reflection required \\
\bottomrule
\end{tabular}

\end{table}



\subsection{Luminosities, Black Hole Masses, and Eddington Ratios}
\label{sec:edd}
\noindent 
We derived the intrinsic, unabsorbed $2\text{--}10\text{ keV}$ flux ($F_{2\text{-}10}$) and luminosity ($L_{2\text{-}10}$) of the sources, corrected for redshift for all three models using the \texttt{cflux} and \texttt{clumin} components. These values were derived from the primary power-law or Comptonization continuum, excluding components associated with soft excess, absorption, and reflection. Consequently, in each model, $\Gamma$ and $L_{2\text{-}10}$ consistently represent the intrinsic, unabsorbed `coronal' emission. We list the measured values of the flux and luminosity in Tables ~\ref{tab:baseline}--\ref{tab:comptonization}.  

To convert the measured $2\text{--}10\text{ keV}$ luminosity into Eddington ratios, we require an independent estimate of $M_{\rm BH}$ for each source. In this study, we adopt the black hole masses from studies utilising `reverberation mapping' where such data were available. We use the `AGN Black Hole Mass Database' \citep{Bentz2015} for adopting the black hole masses. We also reviewed the original discovery papers to gather the reverberation-based mass values. We found that for the two sources REJ\,1034+396 and NGC\,1566, direct reverberation-based mass measurements were not available. Consequently, the mass values for these two targets were obtained from independent estimation methods cited in the research paper, the details of which are provided in Table~\ref{tab:lum_all_models}. We collected the mass values that were determined based on various methods, including the measurement of $\text{H}\beta$ reverberation lags using different `virial factors', `single-epoch scaling relations', and the $M\text{--}\sigma_*$ relationship, along with asymmetric errors.

\begin{figure}
\centering
\includegraphics[width=0.98\linewidth]{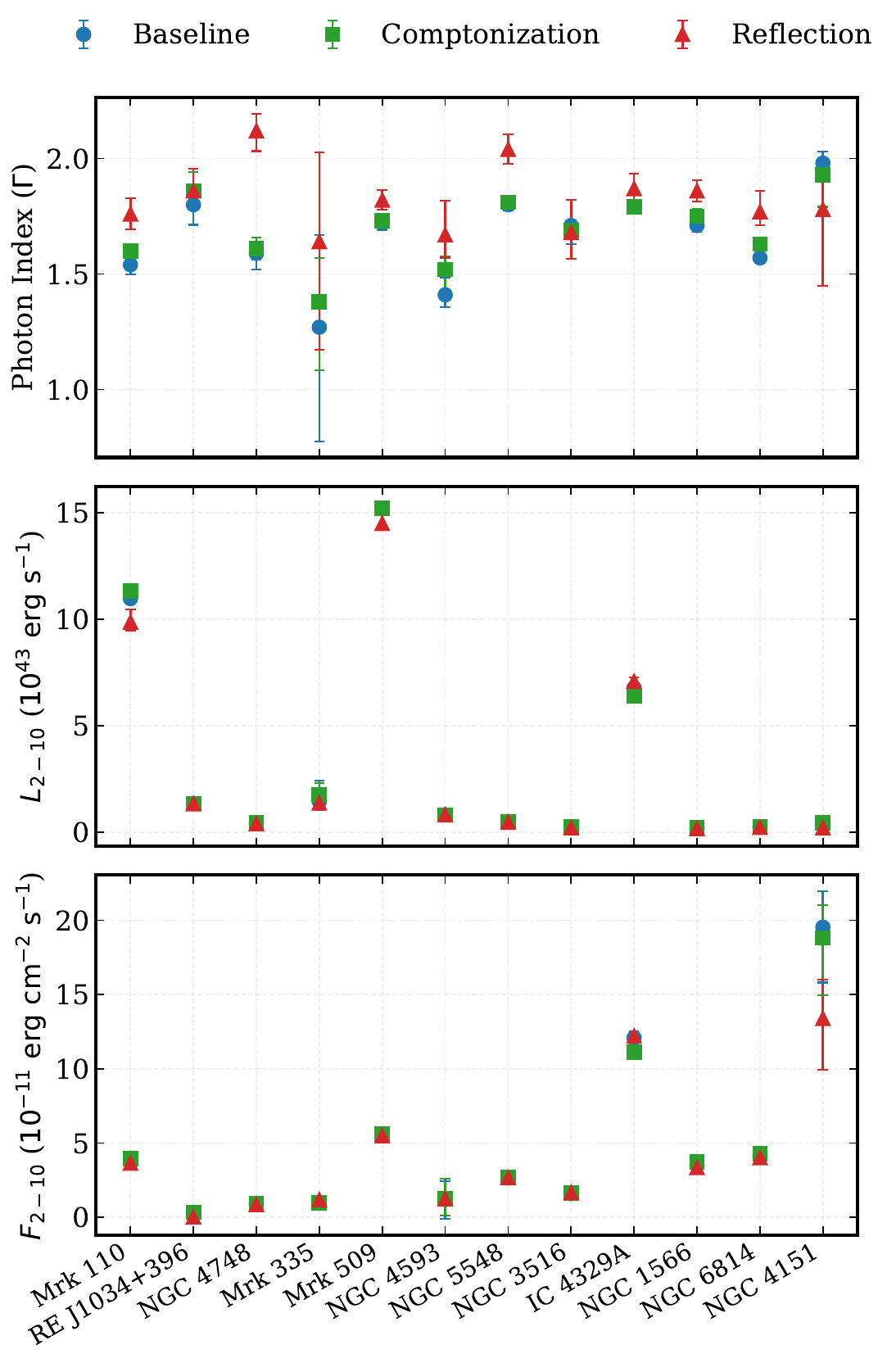}
\caption{The top, middle, and bottom panels of the figure compare the photon index $(\Gamma)$, intrinsic luminosity in the 2–10 keV energy band $(L_{\rm 2-10})$, and intrinsic flux $(F_{\rm 2-10})$, respectively, across the three continuum models for all sources. The results obtained using the Baseline, Reflection, and Comptonization models are presented in Tables~\ref{tab:baseline}--\ref{tab:comptonization}. For clarity, the uncertainties are represented by the average of the quoted asymmetric 90\% confidence intervals.}
\label{fig:gama_lumin_flux_compare}
\end{figure}

We calculated the bolometric luminosity directly from the intrinsic $2\text{--}10\text{ keV}$ luminosity using a constant bolometric correction factor. Specifically, we applied the relation 
\begin{equation}
  L_\mathrm{bol} = \kappa_{2-10}\, L_{2-10},
  \label{eq:bolcorr}
\end{equation}
where $\kappa_{2-10}$ is the bolometric correction factor. The correction factor was set to $\kappa_{2-10} = 20$ for all sources \citep{Marconi2004, Vasudevan2007}
Additionally, we determined the Eddington luminosity using the relation \begin{equation}
  L_\mathrm{Edd} = 1.26 \times 10^{38} \left(\frac{M_\mathrm{BH}}{M_\odot}\right)
  \,\mathrm{erg\,s^{-1}},
  \label{eq:ledd}
\end{equation}
and the resulting Eddington ratio is $\lambda_{\rm Edd} = L/L_{\rm Edd}$.
We compiled these values and listed them in Table~\ref{tab:lum_all_models}. We also listed adopted black hole mass values in Table~\ref{tab:lum_all_models}. While analysing the $\Gamma\text{--}\eddr$ trend, we consider the mass values along with the asymmetric errors.

\input{Ledd_Lbol.tex}


\subsection{Regression methodology}
\label{sec:regression}

To investigate the relationship between the various parameters such as X-ray photon index $(\Gam)$, the Eddington ratio $(\eddr)$, the intrinsic luminosity $(L_{2-10})$ in the 2-10 keV energy range, the black hole mass $(M_{\rm BH})$, the cutoff energy $(E_{\rm cut})$, $kT_{\rm e}$, and the optical depth $(\tau)$, we employ an errors-in-variables regression that accounts for measurement uncertainties in both variables and allows for additional intrinsic scatter. This approach is preferable to relying solely on the Pearson and Spearman correlation coefficients, which do not explicitly account for measurement errors and may consequently underestimate the strength of an underlying relationship in a small sample. For example, the dependent variable is $y_i=\Gam_{i}$, and the independent variable
is $x_i=\leddr_{i}$. We calculate the Eddington ratios using the adopted bolometric correction and black hole masses. We estimate their asymmetric uncertainties by Monte Carlo propagation of the luminosity and mass uncertainties, using 200000 realisations per source and retaining the 16th, 50th, and 84th percentiles of the resulting $\leddr$ distribution. We assess the dependence of $\Gam$ on
$\leddr $ and other parameters using two complementary regression
methods that retain the uncertainties of the asymmetric measurement. 

Firstly, we use the skewed weighted-bootstrap (SWB) least squares method, which represents the measurement uncertainties using a two-piece normal
distribution with separate lower and upper widths \citep{John1982,Barlow2004,Wallis2014}. For each of 5000 bootstrap realisations,
the sources are resampled with replacement, and the measured
$x_i$ and $y_i$ values are independently perturbed according to
their respective two-piece normal error distributions. A weighted
linear regression,
\begin{equation}
    y_i=\alpha+\beta x_i,
\end{equation}
is then fitted to each perturbed dataset. The weights are calculated
from the variance of the two-piece normal distribution associated
with the dependent-variable uncertainties,
\begin{equation}
    w_i=\frac{1}{\mathrm{Var}(y_i)}, 
\end{equation}
where
\begin{equation}
\mathrm{Var}(y_i)=
\frac{\sigma_{y,i}^{-2}+\sigma_{y,i}^{+2}}{2}
-\frac{(\sigma_{y,i}^{+}-\sigma_{y,i}^{-})^2}{2\pi}.
\end{equation}
The fitted slope and intercept distributions are summarised by
their medians, with the 16th and 84th percentiles providing the
lower and upper uncertainty bounds, respectively. An empirical
two-sided significance measure for a zero slope is calculated as
$ p=2\min[f(\beta>0),f(\beta<0)]$, where $f$ denotes the fraction
of bootstrap slopes with the indicated sign. This approach
propagates measurement uncertainties and sample-composition
variability through resampling \citep{Efron1993}.
However, the weighted least-squares objective explicitly weights
the dependent-variable uncertainties only; uncertainties in the
independent variable enter through perturbation of the sampled
$x_i$ values rather than through an errors-in-variables likelihood.

Secondly, we use an asymmetric D'Agostini maximum-likelihood (DAML) regression method as an independent approach; we use the errors-in-variables
likelihood of \citet{DAgostini2005}, which accounts for measurement
uncertainties in both coordinates and an additional intrinsic
scatter term. For the linear relation
$y_i=\alpha+\beta x_i$, the effective variance is
\begin{equation}
    V_i=\sigma_{\rm int}^{2}
       +\sigma_{y,i}^{2}
       +\beta^{2}\sigma_{x,i}^{2},
\end{equation}
where $\sigma_{\rm int}$ denotes the intrinsic scatter. The
parameters $\alpha$, $\beta$, and $\sigma_{\rm int}$ are obtained
by minimising
\begin{equation}
-2\ln\mathcal{L}=
\sum_{i=1}^{N}
\left[
\ln V_i+
\frac{(y_i-\alpha-\beta x_i)^2}{V_i}
\right],
\end{equation}
up to an additive constant. In the implementation, the asymmetric
uncertainties in the independent variable are symmetrised using
$\sigma_{x,i}=(\sigma_{x,i}^{-}+\sigma_{x,i}^{+})/2$. The
dependent-variable uncertainty is initially symmetrised in the
same way to obtain an initial weighted linear fit. The likelihood
is subsequently optimised using the asymmetric-error prescription
of \citet{Barlow2004} and \citet{DAgostini2004}; the lower uncertainty
$\sigma_{y,i}^{-}$ is selected when a point lies above the trial
regression line, whereas the upper uncertainty $\sigma_{y,i}^{+}$
is selected when it lies below. The uncertainty assignments are
updated according to the residuals, and the likelihood optimisation
is repeated until the assignments and fitted parameters converge
or the iteration limit is reached.

Parameter uncertainties for the second method are estimated from 500
bootstrap realisations. In each realisation, the sources are
resampled with replacement, and both coordinates are perturbed
using their respective two-piece normal distributions. The
asymmetric maximum-likelihood fit is then repeated, and the
16th, 50th, and 84th percentiles of the bootstrap slope and
intercept distributions are used to characterise their uncertainties.
The reported central slope and intercept are taken from the
maximum-likelihood fit to the original data, whereas the percentile
intervals are derived from the bootstrap distributions. The
two-sided significance measure for a zero slope is estimated from
the fraction of bootstrap slopes above and below zero, as in
the first method.

Lastly, we calculate the Pearson product-moment coefficient
$r$ and Spearman rank coefficient $\rho$, together with their
associated $p$-values, as complementary measures of linear and
monotonic association, respectively. These coefficients are
calculated from the measured values without explicit propagation
of their uncertainties and are therefore interpreted alongside,
rather than as substitutes for, the regression results. Comparing
the two fitting methods across the three spectral models allows
us to assess the sensitivity of the inferred
$\Gam$--$\leddr$ and other relationship to
the weighting scheme, asymmetric-error treatment, and inclusion
of intrinsic scatter.


\section{Results}
\label{sec:results}

\subsection{Spectral Fitting Results}
\label{sec:spec_results}
We noticed that the sources were simultaneously observed multiple times by the SXT and LAXPC instruments on board AstroSat. For our analysis, we selected only the most suitable data with the highest exposure time. We listed the detailed information about the sources in Table~\ref{tab_obslog}. We extracted the light curves and spectra for all the sources following the methods described in Section~\ref{sec:sxt} and Section~\ref{sec:laxpc}. Additionally, we fitted the individual and combined SXT and LAXPC spectra using the method discussed in Section~\ref{sec:spec} to determine the continuum more accurately. Here, we present the results of best-fit spectral parameters for 12 sources observed during the 2016–2019 period. We show the best-fit parameter values in Tables~\ref{tab:baseline},\, \ref{tab:reflection}, and \ref{tab:comptonization} for the baseline, reflection, and Comptonization model fits, respectively. In these tables, we have included all values determined for the unabsorbed intrinsic flux and luminosity at the redshift distance in the 2–10 keV energy range. The combined spectral fitting plots of IC~4329A for the baseline, reflection, and Comptonization models are presented in Figures~\ref{fig:base_spec}, \ref{fig:refl_spec}, and \ref{fig:comp_spec}, respectively. In Section~\ref{sec:spec}, we discussed that the reflection model is considered the best-fit model for this study. It is observed here that for the reflection model, the mean reduced chi-square ($\chi^2/\text{dof}$) is 1.230, which is lower than that of the other models (1.329 for the baseline model and 1.373 for the Comptonization model).

In this study, the reflection model is established as the primary one (Section~\ref{sec:modelselection}); it is now crucial to analyse how each fitted parameter varies \emph{across} the three different parameterisations for the same 12 sources. This comparative analysis is a decisive tool in itself, as it reveals which features remain robust across fits and which depend on the specific model.

The cross-normalisation constant $C_{\rm SXT/LAXPC}$ remains remarkably stable across all three models for a given source, e.g. in the cases of NGC\,4748 ($C = 1.32$--$1.38$) and Mrk\,335 ($C=0.64$--$0.65$) regardless of the parameterisation used. This confirms that the relative calibration between SXT and LAXPC is not sensitive to the choice of continuum model. An important trend is noteworthy here: Mrk\,335, the faintest source in the sample (81-92 dof), yields the best (closest to unity) reduced $\chi^2$ values (0.93–1.12) across all models. This is because its low count rate prevents a statistically robust distinction against any plausible continuum shape. In contrast, the high-quality data for NGC 6814 (476–478 dof) reveal genuine residual structure, even under the best-fitting reflection model ($623/476 = 1.31$). This is a common effect in high signal-to-noise X-ray spectroscopy, where greater statistical precision exposes subtle systematic discrepancies that would not be detected in relatively noisy fits.

We observe that four NLS1 galaxies (Mrk~110, Mrk~335, NGC~4748, RE~J1034+396), also exhibit weak or limited intrinsic absorption across all three spectral models. This indicates that substantial line-of-sight absorption is not required to describe their X-ray spectra, although it does not necessarily imply that NLS1 galaxies generally have lower intrinsic absorption than other Seyfert types.

We found that Mrk~335 was in a low-flux state \citep{Ezhikode2021}, exhibiting a relatively hard X-ray spectrum with $\Gamma=1.64^{+0.388}_{-0.467}$, consistent with the presence of intrinsic absorption. Mrk~110 shows a photon index of $\Gamma=1.76\pm0.068$ and a soft-excess component with a blackbody temperature of $kT=0.24$,keV. NGC~4748 exhibits a steeper spectrum, with $\Gamma=2.12^{+0.073}_{-0.088}$, accompanied by a prominent soft excess. RE~J1034+396 has $\Gamma=1.86^{+0.097}_{-0.068}$ and a soft-excess component with $kT_=0.10\pm0.004$,keV. This source is also known for its quasi-periodic oscillation (QPO) and near-Eddington accretion state \citep{Middleton2009}.

The Sy1 galaxies in our sample show a range of photon indices in the reflection-model fits, rather than a uniform intermediate spectral slope. NGC\,5548 and NGC\,3516 exhibit relatively hard spectra, with $\Gamma=1.67^{+0.149}_{-0.099}$ and $\Gamma=1.68^{+0.141}_{-0.113}$, respectively. In contrast, NGC\,4593 shows a steeper spectrum, with $\Gamma=2.04^{+0.065}_{-0.064}$, while Mrk\,509 has an intermediate value of $\Gamma=1.82\pm0.043$. These results indicate substantial spectral diversity among the Sy1 galaxies in our sample, cautioning against interpreting the photon index as a uniform property of this optical classification.

We also find that for two broad-line sources (Sy1.5), a full partial-covering ionised absorber (\textsc{zxipcf}) is required in all models. IC 4329A hosts a relatively light and near-neutral absorber. Its $\Gamma$ is $1.87^{+0.065}_{-0.064}$; column density is $N_H^{\rm W}\simeq0.67$--$0.72\times10^{22}\,{\rm cm}^{-2}$; the ionisation parameter is $\log\xi\lesssim0.55$--$0.64$; and its covering fraction (CF) is 0.72–0.78 ($\log\xi \lesssim 0.55$) consistent with the detailed \textit{Astro}Sat analysis of \citet{Tripathi2021}. On the other hand, NGC~4151 hosts a much heavier absorber. Its column density is $N_H^{\rm W}\simeq20.7$--$45.8\times10^{22}\,{\rm cm}^{-2}$; and its CF is $=0.91$--$0.96$. It is more than ten times denser than that of IC 4329A. This result is consistent with the well-known complex, multi-zone absorption observed in NGC\,4151. NGC\,5548 exhibits a simple (non-partial-covering) neutral column. Its density is $N_H^{\rm int}\simeq4.4$--$6.0\times10^{21}\,{\rm cm}^{-2}$. This is the most substantial neutral column density in the sample. The remaining broad-line Seyfert galaxies (NGC 4593, Mrk 509, NGC 1566, NGC 6814) show little to no intrinsic absorption.

We compare the photon index ($\Gam$), intrinsic flux ($F_{2-10\,\rm keV}$), and intrinsic luminosity ($L_{2-10\,\rm keV}$) obtained from the three spectral parameterisations in Figure~\ref{fig:gama_lumin_flux_compare}. For almost all sources, the reflection model yields a steeper $\Gam$ than the baseline and Comptonization models. This behaviour is expected because models without an explicit reflection component may compensate for spectral curvature associated with the Compton hump by flattening the power-law continuum (Section~\ref{sec:modelselection}). NGC~4151 is the notable exception; its reflection-model photon index ($\Gam=1.82$) is lower than those obtained with the baseline ($\Gam=1.98$) and Comptonization ($\Gamma=1.93$) models. Furthermore, its photon-index uncertainty ($\pm0.5$) is the largest in the sample, indicating substantial parameter degeneracy. This behaviour likely arises from the interplay between strong disc reflection ($N_{\rm xillver}=10.33\times10^{-4}$), the second-highest value in the sample) and substantial line-of-sight absorption by a high-column-density, nearly fully covering absorber. The combination of intrinsic continuum shape, reflection, and absorption introduces a three-way degeneracy that complicates the determination of $\Gam$. Because the baseline and Comptonization models do not explicitly account for reflection, they cannot adequately capture this degeneracy, potentially yielding apparently tighter constraints on $\Gam$ that are nevertheless model-dependent and biased.

Table~\ref {tab:reflection} lists the parameters of the best-fitting reflection model and arranges the sources in ascending order of the excess blackbody soft temperature $kT_{bb}$. The sequence is NGC~5548 (64 eV) $<$ NGC~4593 (75 eV) $<$ NGC~3516 (81 eV) $<$ NGC~4151 (115 eV) $<$ Mrk~509 (126 eV) $<$ RE~J1034+396 (103 eV) $<$ Mrk~335 (201 eV) $\simeq$ NGC~4748 (198 eV) $<$ Mrk~110 (234 eV) $<$ NGC~6814 (338 eV) $<$ NGC~1566 (347 eV) $<$ IC~4329A (361 eV). This sequence allows us to examine how reflection properties vary with the accretion rate across the sample. In this sequence, four NLS1 galaxies fall in the intermediate range, with values between 100 and 230 eV. In contrast, broad-line Seyfert galaxies are distributed across the entire range. The coolest sources are NGC~5548 and NGC~4593 ($\lesssim$ 75 eV), while the hottest sources are IC~4329A, NGC~1566, and NGC~6814 ($\gtrsim$ 340 eV). This trend is significant for comparing NLS1 and broad-line galaxies. We will revisit this aspect in Section~\ref{sec:discussion}.

In the reflection model, a genuine (non-limit) detection of $E_{\text{cut}}$ was obtained for nine sources. 

Additionally, for RE~J1034+396, $E_{\text{cut}}$ was fixed at 300 keV, as reflection is not statistically required for that source (Table \ref{tab_modelcomparison}). The remaining two sources yielded only lower limits, ranging from 105 keV to 147 keV. This set of sources differs from the $kT_{\rm e}$ values derived from coronal analysis using Comptonization models. This is because $E_{\rm cut}$ (the illumination-continuum cutoff, constrained by the reflection spectrum) and $kT_{\rm e}$ (the Comptonization electron temperature, constrained by continuum curvature) are sensitive to different parts of the fit. We do not attempt to reconcile these two values here. The normalisation of the reflection component, $N_{\rm xillver}$, spans nearly three orders of magnitude. The lowest value was found in RE~J1034+396 ($<0.11 \times 10^{-4}$), consistent with the reflection being statistically unnecessary. The highest values were observed in NGC~6814 ($52.2 \times 10^{-4}$) and NGC~4151 ($10.3 \times 10^{-4}$). For these two sources, Table~\ref{tab_modelcomparison} clearly demonstrates that reflection is essential; thus, the fitted reflection strength is logically consistent with the significance indicated by the $F$-test.

The intrinsic luminosity in 2–10 keV energy band varies slightly depending on the model for the same source shown in Figure~\ref{fig:gama_lumin_flux_compare}. For instance, in the case of Mrk 110, the value is $10.97 \times 10^{43} \text{ erg s}^{-1}$ for the baseline model; it is $9.87 \times 10^{43} \text{ erg s}^{-1}$ for the reflection model; whereas it is $11.3 \times 10^{43} \text{ erg s}^{-1}$ for the Comptonization model. This discrepancy arises because each continuum shape attributes different portions of the total observed flux to the "primary" component. For this reason, in Sections \ref{sec:edd} and \ref{sec:coronal_prop}, we consistently pair the $\Gamma$ of a specific model with the $L_{2-10}$ from that same model; we never mix luminosity and photon index values derived from different models.

\subsection{The $\Gam-\eddr$, $\Gam-L_{2-10}$, and $\Gam-\mbh$ planes}
\label{sec:pho_ledd}

\begin{figure}
\centering
\includegraphics[width=0.98\linewidth]{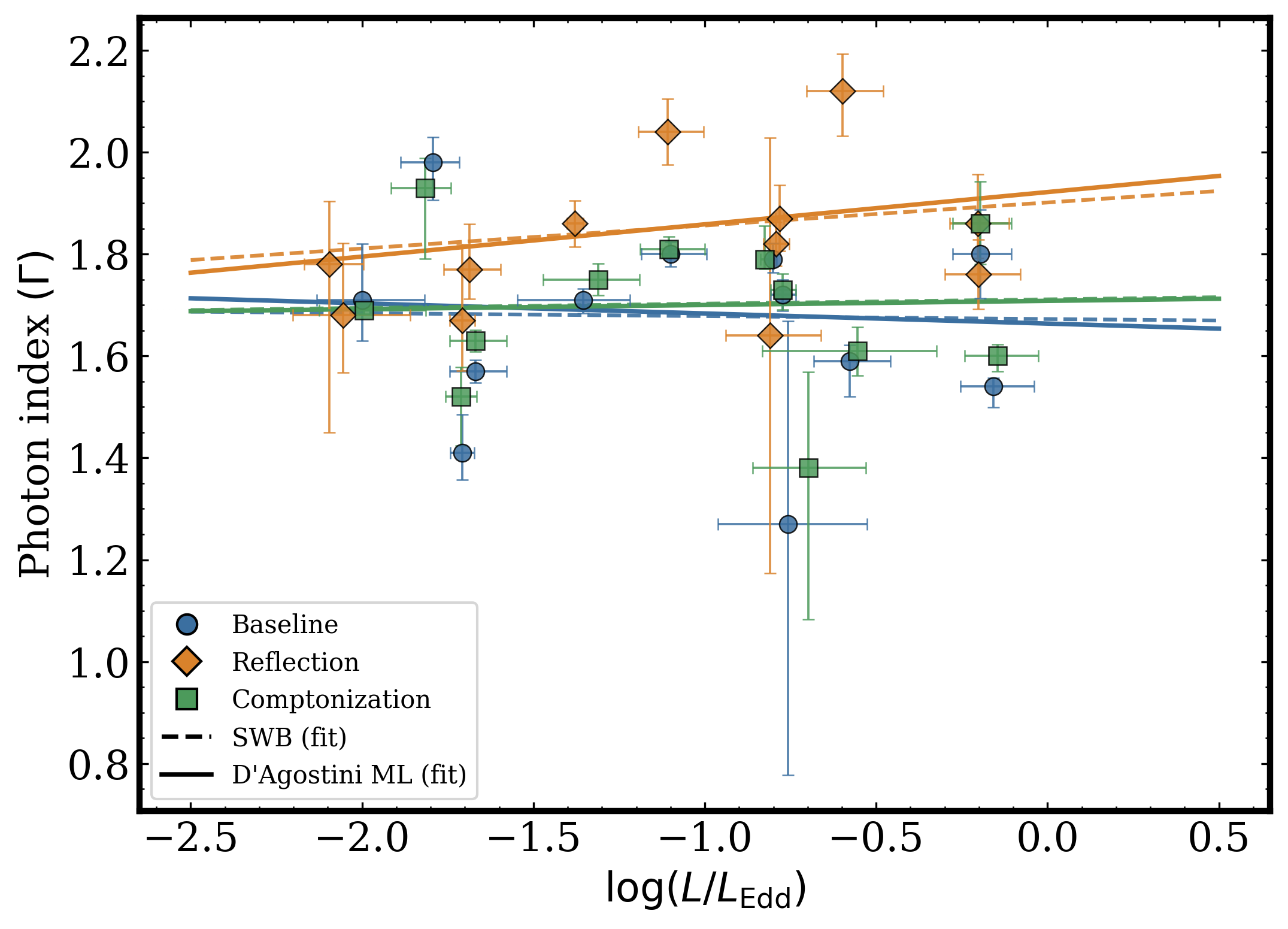}
\caption{Scatter plots of the X-ray photon index $(\Gam)$ versus Eddington ratio $(\eddr)$ for the baseline (blue), reflection (orange) and Comptonization (green) models. Horizontal error bars include propagated uncertainties in black hole mass, luminosity and bolometric correction. Solid and dashed lines denote the best-fitting relations obtained using the skewed weighted-bootstrap and D’Agostini maximum-likelihood methods, respectively.}
\label{fig:compare_ph_ed}
\end{figure}

Here, we explore the possible relation between the photon index ($\Gam$) and the Eddington ratio ($\eddr$) to understand the accretion properties of the Seyfert 1 galaxies. Figure~\ref{fig:compare_ph_ed} shows the plot of the photon index versus Eddington ratio of 12 sources for three spectral models. Several previous studies reported a robust correlation between $\Gam$ and $\eddr$, in the form 
\begin{equation}
\Gam = m\leddr+c,
\label{eq:eddr_equ}
\end{equation}
where m represents the slope. A study of 35 moderately high-luminous AGNs conducted using XMM-Newton and other instruments \citep{Shemmer2006, Shemmer2008} observed a robust correlation between $\Gamma$ and $\lambda_{\text{Edd}}$, with a slope of $m=0.31\pm0.01$. \citet{Risaliti2009} performed a detailed spectral analysis of $\sim$ 400 Sloan Digital Sky Survey (SDSS)/XMM-Newton quasars
survey and noted a significant correlation between these two parameters. \citet{Brightman2013} found a slope $m=0.32\pm0.05$ for a sample of 69 X-ray bright AGNs observed by Chandra and XXM-Newton. One important piece of work that is done by \citet{Trakhtenbrot2017} includes a sample of 228 hard X-ray selected AGN from \textit{Swift}-BAT AGN Spectroscopic Survey (BASS) and reports the correlation slope $m=0.15$. As per the reported result, the $\Gam-\eddr$ relation varies depending on the sample size and AGN type, X-ray energy range, luminosity range and also depending on the type of model used to determine $\Gam$.

In this study, we employed three X-ray spectral models in our analysis to examine the variation of the $\Gam-\eddr$ correlation. We have also examined the dependence of the slope of the aforementioned relationship on the models used to fit the broadband X-ray data. We present the relationship between the X-ray photon index and the Eddington ratio in Figure \ref{fig:compare_ph_ed}, showing the values of $\Gam$  for the \texttt{power-law} continuum, \texttt{nthComp} Comptonization, and \texttt{xillver} reflection models that characterise the X-ray emission.

We applied the skewed weighted-bootstrap (SWB) fitting method to derive the correlation relation for the reflection model, as follows:
\[
\Gamma = 1.901^{+0.106}_{-0.076} + 0.05^{+0.08}_{-0.07}\,\leddr, ~~~\text{and}~~ p=0.48
\]
and the D'Agostini asymmetric maximum-likelihood (DAML) fit method, yielding
\[ \Gamma = 1.922^{+0.109}_{-0.086} + 0.063^{+0.095}_{-0.070} \,\leddr, ~~\text{and}~~p = 0.272 \]
where the intrinsic scatter is $\sigma_{\rm int}=0.084$. The two-sided bootstrap significance for the slope is $p_{\rm boot}=0.52$; that is, the slope is not statistically significant. We also obtained intrinsic scatter values of $\sigma_{int}$ = $0.130$, and $0.089$ for the baseline and Comptonization models, respectively. The slope is not statistically significant, but in contrast to the results of the baseline and Comptonization models, it now exhibits the expected sign based on empirical data (steeper $\Gam$ at higher $\eddr$); the values of the Pearson and Spearman coefficients ($r=0.36$, $p=0.25$; $\rho=0.38$, $p=0.23$) obtained from the same data are also consistent with this finding. 

Our findings reveal a very weak correlation between $\Gam$ and $\eddr$; this is consistent with the slope of $m \sim 0.03-0.06$ reported for a large sample of AGNs observed by \textit{Nu}STAR, XMM-Newton, and \textit{Swift}-BAT \citep{Kamraj2022}.

\begin{figure}
\centering
\includegraphics[width=0.48\textwidth]{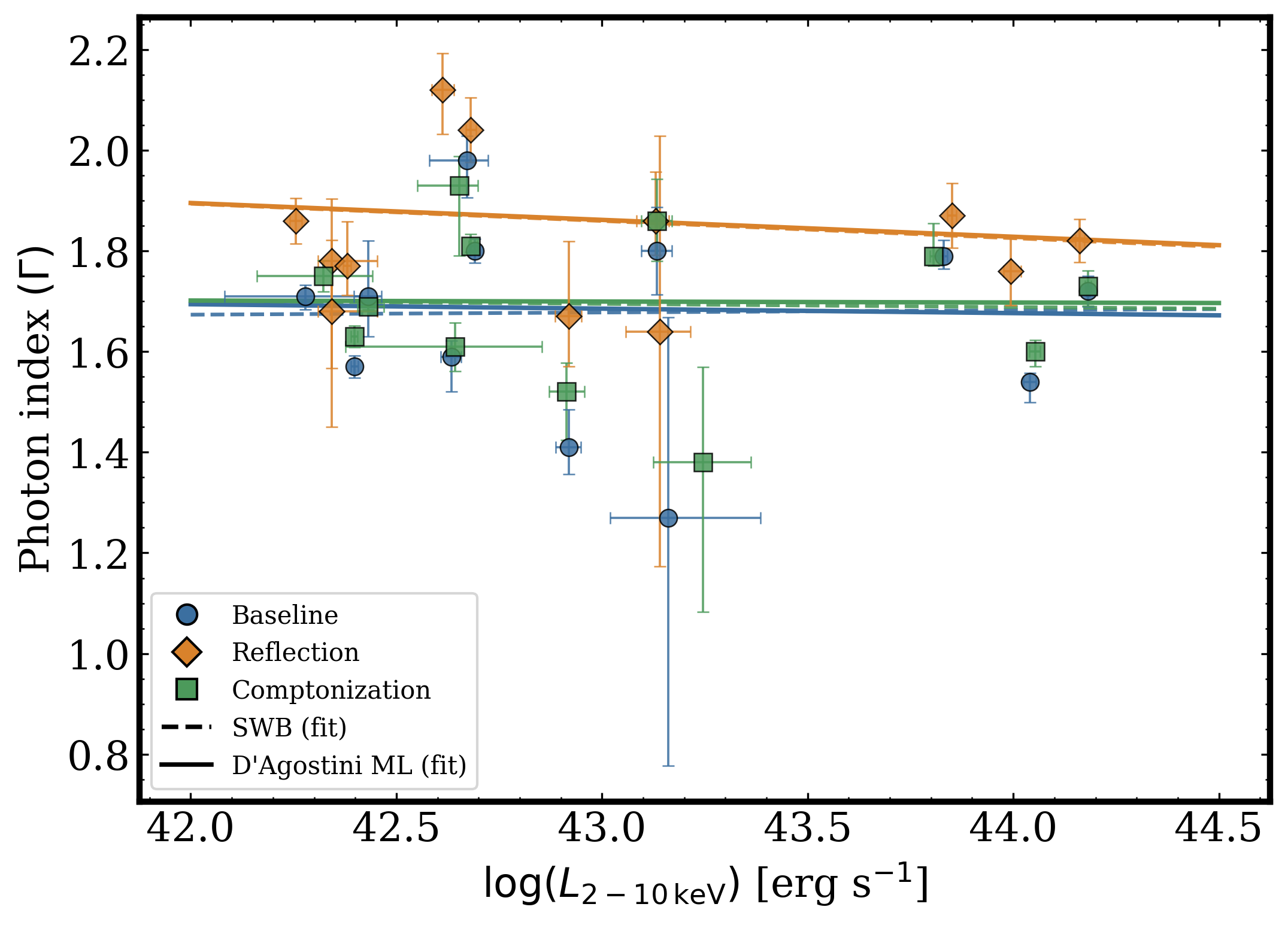}
\caption{Scatter plot of the X-ray photon index $(\Gam)$ versus intrinsic 2–10 keV luminosity $(L_{\rm 2-10})$ for the baseline (blue), reflection (orange) and Comptonization (green) models. Solid and dashed lines represent the best-fitting linear relations obtained using the skewed weighted bootstrap and D’Agostini maximum-likelihood methods, respectively. The comparison illustrates the consistency of the $\Gam-L_{\rm 2-10}$ relation across the three spectral models and the two regression methods.}
\label{fig:gamma_lumin}
\end{figure}

\begin{figure}
\centering
\includegraphics[width=0.48\textwidth]{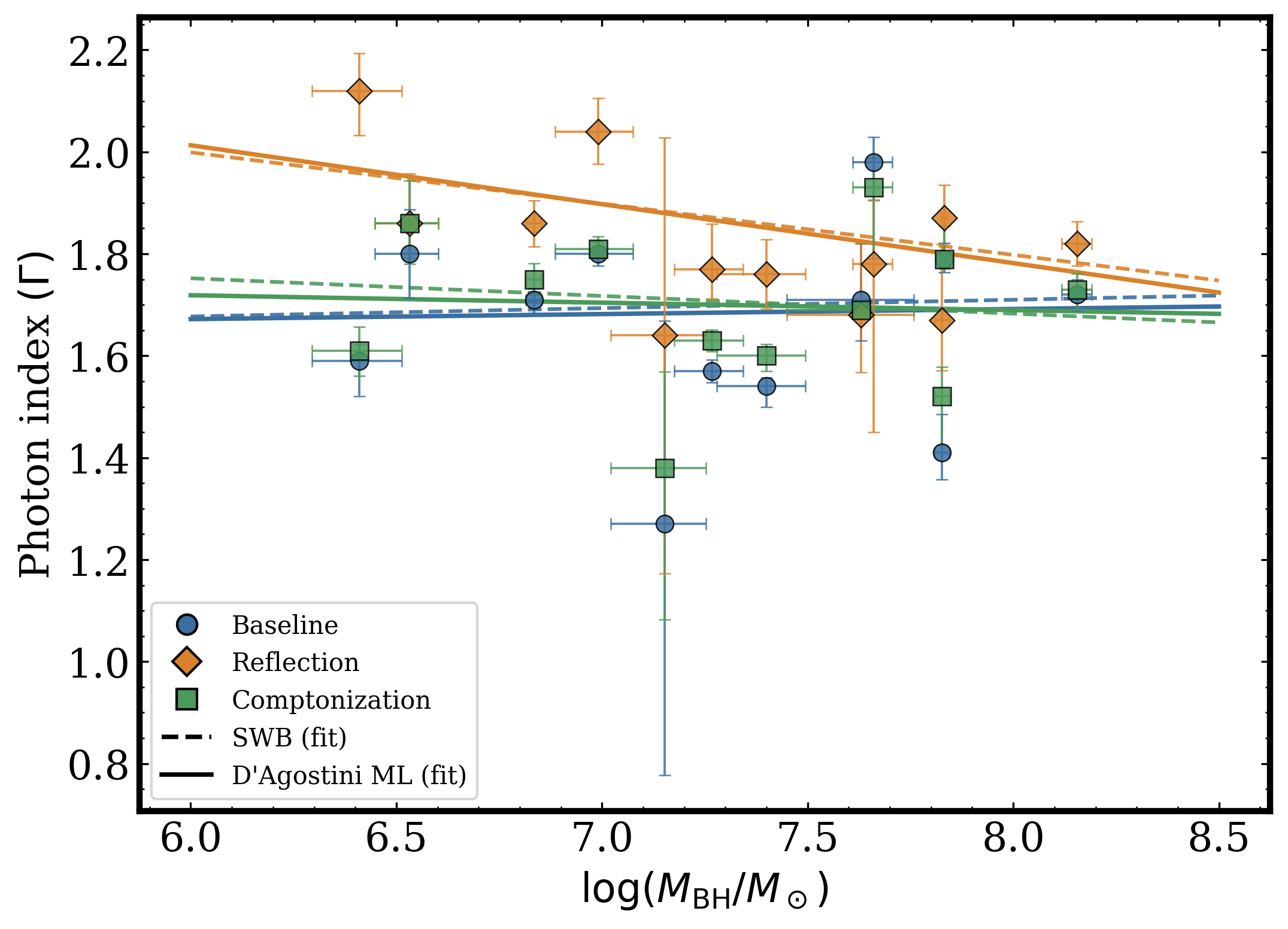}
\caption{Scatter plot of the X-ray photon index $(\Gam)$ versus adopted black hole mass $(M_{\rm BH}/M_\odot)$ for the baseline (blue), reflection (orange) and Comptonization (green) models. Solid and dashed lines represent the best-fitting linear relations obtained using the skewed weighted bootstrap and D’Agostini maximum-likelihood methods, respectively.}
\label{fig:gamma_mbh}
\end{figure}

In our introduction, $\eddr$ was specifically identified as a physical driver of $\Gam$. Therefore, we repeated the same regression analysis separately against $L_{2-10}$ and $M_{\rm BH}$ (Figure~\ref{fig:gamma_lumin}, and \ref{fig:gamma_mbh}). We observe that the luminosity relationship remains unchanged (flat) and statistically insignificant. Applying the SWB fit method, we obtain the relationship $\Gamma=(3.33^{+2.16}_{-1.89})-(0.034^{+0.043}_{-0.050})\log L_{2-10}$ ($p=0.427$); and the relationship obtained using the DAML fit method is $\Gamma=(3.30^{+2.22}_{-2.18})-(0.034^{+0.052}_{-0.051})\log L_{2-10}$ ($p=0.072$ and $\sigma_{int}=0.072$), while the Pearson correlation value is $r=-0.56$ ($p=0.07$) and the Spearman correlation value is $\rho = -0.077$ ($p=0.812$). However, the mass relation for the reflection model is close to the conventional significance level. We find that the result is $\Gamma=2.603^{+0.620}_{-0.474} - 0.101^{+0.062}_{-0.085}\log M_{BH}/\msun$ ($p\sim0.112$) using SWB method; and the relationship for $\Gam$-$M_{BH}/\msun$ is obtained, $\Gam = 2.706^{+0.654}_{-0.502} -0.116^{+0.066}_{-0.090}\log M_{BH}/\msun$, $\sigma_{\rm int}=0.058$, $p\sim0.064$ for the DAML method; Pearson $r= -0.554$, $p=0.062$; Spearman $\rho=-0.375$, $p=0.230$; this indicates a negative trend between $\Gamma-M_{\rm BH}$. This trend was absent in the baseline model ($p=0.99$) and the Comptonization model ($p=0.97$). The intrinsic scatter is smaller for the reflection model ($\sigma_{\rm int} = 0.058$), which is consistent with Section~\ref{sec:modelselection}, indicating that the reflection model has eliminated some of the scatter associated with the reflection hump. We also inferred, looking at the trends, that $\Gam$ may increase slightly with $\eddr$ and decrease with $M_{\rm BH}$ in the reflection model, the uncertainties remain large, and the slopes are still consistent with zero at the 95\% confidence level. We therefore conclude that the X-ray spectral slope is largely independent of the global source properties explored here. The only notable feature is a marginal indication of an anti-correlation between $\Gam$ and $M_{\rm BH}$ in the reflection model, but its significance is insufficient to claim a robust detection.

Figure~\ref {fig:gama_lumin_flux_compare} reveals that the photon indices of the reflection model are more tightly clustered, ranging from 1.64 to 2.12; in contrast, the baseline model showed a range of 1.23–1.98. Two NLS1 galaxies exhibit the higher $\eddr$ values NGC~4748 ($\eddr\simeq0.28$) and RE~J1034+396 ($\eddr\simeq0.64$), which are accreting at or near the Eddington limit. These galaxies show the steeper spectra in the sample ($\Gamma = 2.12$ and $1.86$, respectively). This is qualitatively consistent with the $\Gam - \eddr$ relationship. However, Mrk 110 and Mrk 335 remain exceptions; they exhibit relatively hard and moderate photon indices despite having high $\eddr$ values. The uncertainty is particularly high for Mrk 335, as shown in Table~\ref{tab:reflection}, primarily due to its low count rate (Table~\ref{tab_obslog}). On the other hand, NGC 4151 exhibits the lowest $\eddr$ ($\simeq 0.008$) in the reflection model, but it does not stand out as an outlier with $\Gam$. Its value is $\Gam = 1.82$, compared to 1.98 in the baseline model, indicating that the reflection component has correctly accounted for the curvature. The simple power-law of the baseline model translated that curvature into an unusually hard $\Gamma$. Therefore, a reflection model is more appropriate for a source like NGC 4151, which is heavily absorbed and exhibits strong reflection (Section \ref{sec:modelselection}). \textcolor{blue}{It is believed that the output power of the corona drives the X-ray luminosity.}


\subsection{High-Energy Cutoff and AGN Physical Properties }
\label{sec:corona_high_cut}
\begin{figure*}
\centering
\includegraphics[width=\linewidth]{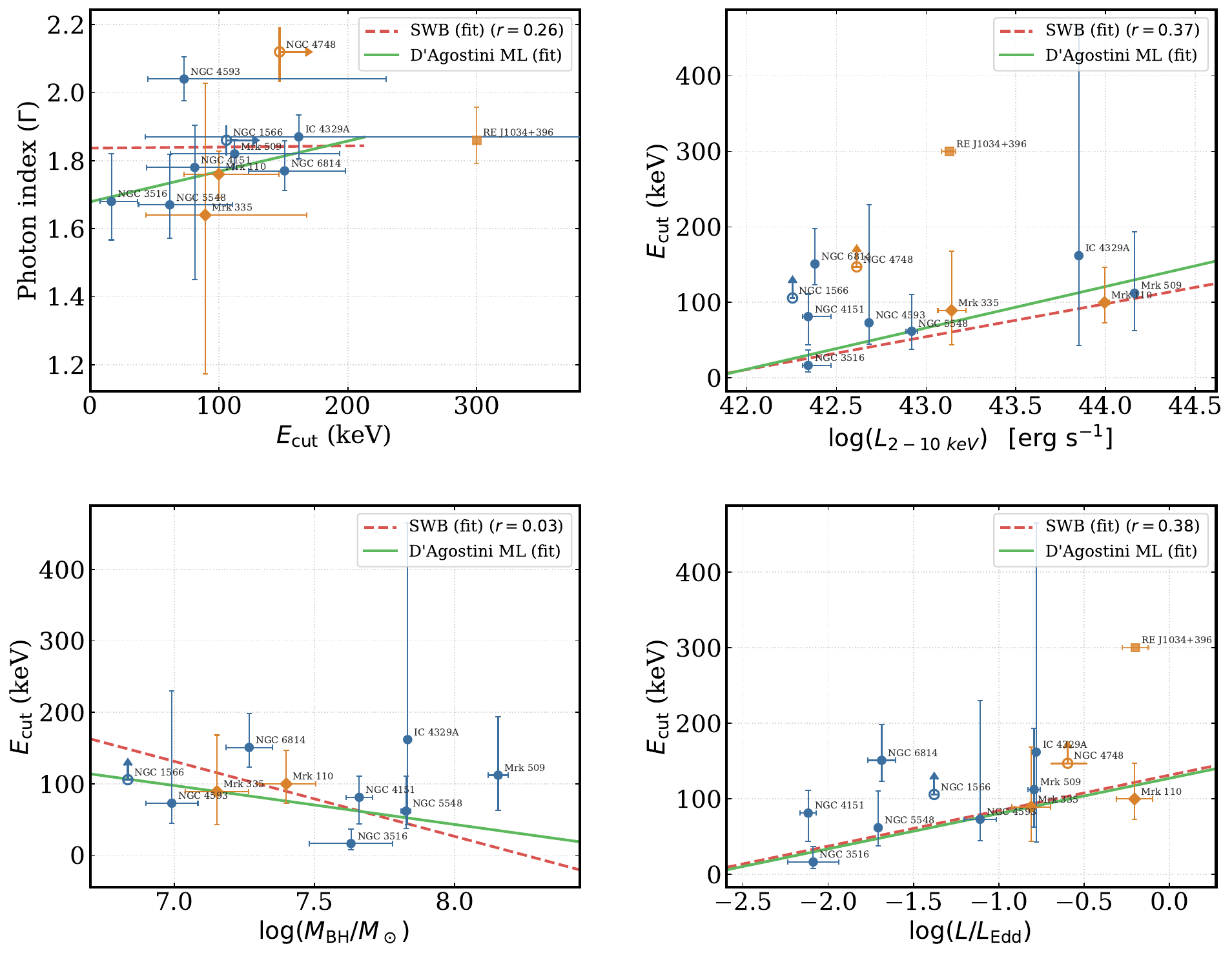} 
\caption{High-energy cut-off energy ($E_{\rm cut}$) versus the X-ray photon index ($\Gamma$; top left), intrinsic 2--10~keV luminosity ($L_{\rm 2-10}$; top right), black hole mass ($M_{\rm BH}$; bottom left) and Eddington ratio ($\lambda_{\rm Edd}$; bottom right). The black hole masses are adopted from the literature, while the relevant coronal parameters are obtained from the \texttt{xillver} spectral fits.}
\label{fig:corona_ecut_multi}
\end{figure*}

We explore the relationships between the high-energy cutoff ($E_{\rm cut}$) and several key AGN properties, namely the photon index ($\Gamma$), X-ray luminosity ($L_{\rm 2-10}$), black hole mass ($M_{\rm BH}$), and Eddington ratio ($\eddr$), using the reflection model; it shows only a lower limit and the results are shown in Figure~\ref{fig:corona_ecut_multi}. The $E_{\rm cut}$-$\Gamma$ relation exhibits a weak positive correlation ($\rho_{\rm boot} \simeq 0.26$), indicating that sources with steeper X-ray continua tend to display moderately higher cutoff energies, consistent with the findings of \citet{Tortosa2018}. Nevertheless, the relation is characterised by substantial scatter, with a broad range of $E_{\rm cut}$ values observed across the full range of photon indices.

In Figure \ref{fig:corona_ecut_multi}, the top-right panel illustrates the dependence of the high-energy cutoff ($E_{\rm cut}$) on the intrinsic 2-10 keV luminosity. We find a weak positive correlation ($\rho_{\rm boot} \simeq 0.37$), suggesting that sources with higher luminosities tend to exhibit moderately larger cutoff energies. Nevertheless, the substantial scatter indicates that luminosity is not the dominant parameter governing $E_{\rm cut}$, as sources spanning a broad range of luminosities display comparable cutoff energies. Relative to broad-line Seyfert galaxies, NLS1s preferentially occupy the lower-$E_{\rm cut}$ regime, although the two populations exhibit substantial overlap. Across the sample, $E_{\rm cut}$ spans approximately 50-300 keV, with the highest cutoff energies occurring almost exclusively among the most luminous sources.

The bottom-left panel of Figure \ref{fig:corona_ecut_multi} shows the relationship between the high-energy cutoff ($E_{\rm cut}$) and black hole mass ($M_{\rm BH}$). We found no significant correlation between these quantities ($\rho_{\rm boot} \simeq 0.03$). Cutoff energies span a broad range across the entire black hole mass distribution, indicating that the characteristic coronal energy scale does not vary systematically with $M_{\rm BH}$ over the parameter space probed. NLS1s and broad-line Seyfert galaxies occupy similar regions of the diagram, with no clear evidence for a mass-dependent separation between the two populations.

The bottom-right panel presents the dependence of $E_{\rm cut}$ on the Eddington ratio ($\lambda_{\rm Edd}$). Among the parameters investigated, this relation exhibits the strongest trend, although the correlation remains weak ($\rho_{\rm boot} \simeq 0.38$). This result contrasts with the findings of \citet{Ricci2018}, which reported an anti-correlation between $E_{\rm cut}$ and Eddington ratio when lower limits on the cutoff energy were included. Similarly, \citet{Tortosa2018} found only a marginally negative correlation ($\rho = -0.11$) using sources with constrained cutoff-energy measurements. Consistent with our results, however, they did not identify any statistically significant dependence of the high-energy cutoff on either black hole mass or Eddington ratio.

\subsection{Coronal Properties: Optical Depth and Coronal Temperature}
\label{sec:coronal_prop}

The Comptonization model fit (Table~\ref{tab:comptonization}) yields the coronal electron temperature $kT_{\rm e}$ alongside $\Gamma$. The physical parameters such as the coronal electron temperature $kT_{\rm e}$ and the optical depth $\tau$  characterise the AGN coronae. The optical depth could not be measured directly, as it is not a free parameter in the used \textsc{nthcomp} model. We estimated the optical depth $\tau$ using the following relationship between $kT_{\rm e}$, $\Gamma$, and $\tau$ for a spherical corona ($\tau \gtrsim 1$) which is given by \citet{Zdziarski1996, Zycki1999}: 

\begin{equation}
\label{eq_pho_en_op}
\Gamma = \sqrt{\frac{9}{4} + \frac{3}{\theta\,\tau(\tau+3)}} - \frac{1}{2}
\end{equation}
where $\theta$ is the electron temperature normalised to the electron rest energy, i.e., \[\theta \equiv \frac{kT_{\rm e}}{511\,{\rm keV}}\]
We invert the above equation to give the expression below from \citet{Fabian2015, Tortosa2018, Kamraj2022},
\begin{equation}
\label{eq_op_pho}
\tau = \sqrt{\frac{9}{4} + \frac{3}{\theta \times ((\Gam+1/2)^2 - 9/4)}} - 3/2
\end{equation}
to determine $\tau(\Gamma,\, kT_{\rm e})$ using the values of fitted parameters, i.e., $\Gamma$ and $kT_{\rm e}$ for each source. We do not use a separate Comptonization fit for slab or a sphere geometry. 

But the current SXT+LAXPC bandpass extends only up to $\sim$20 keV; consequently, for 5 of the 12 sources, $kT_{\rm e}$ represents only a \emph{lower limit} (NGC~4593, Mrk~509, NGC~3516, IC~4329A, and NGC~1566; Table~\ref{tab:comptonization}). This is because, for a fixed $\Gamma$, a higher actual $kT_{\rm e}$ results in a lower $\tau$. For RE J1034+396, $kT_{\rm e}$ was fixed at 100 keV, and the source was excluded from the analysis. The values of $kT_{\rm e}$ and $\tau$ are presented in Table~\ref{tab:corona}. Uncertainties in the fits (often asymmetric) were propagated using Monte Carlo sampling. 

\begin{figure}
\centering
\includegraphics[width=0.48\textwidth]{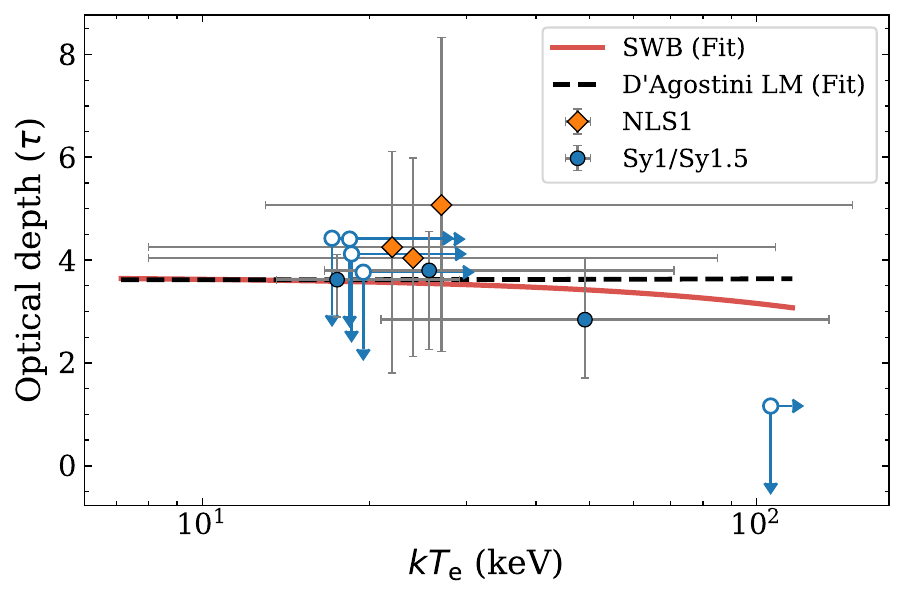}
\caption{Coronal electron temperature $(kT_{\rm e})$ versus optical depth $(\tau)$, derived from the Comptonization-model fits (Table~\ref{tab:comptonization}) using the relation of \citet{Zdziarski1996}. Filled symbols denote detections, while open symbols with arrows indicate limits for six of the 11 sources, as described in Section~\ref{sec:coronal_prop}. Neither regression is statistically significant.}
\label{fig:tau_tem_corona}
\end{figure}

\input{tab_corona.tex}

First, we present the optical depths ($\tau \simeq 2.9-5.03$) for the six tightly constrained detections. We also estimate the mean and median optical depth for our sample to be $3.937^{+0.749}_{-0.777}$ and $3.701^{+0.553}_{-0.651}$, respectively.  These align well with the results of \citet{Kamraj2022} in their larger sample (195 objects) of \textit{Nu}STAR/\textit{Swift}-XRT/XMM-Newton Seyfert 1 galaxies. These results support the internal consistency of the Comptonization fits, despite our limited bandpass. Figure~\ref{fig:tau_tem_corona} shows the relationship between the coronal electron temperature ($kT_{\rm e}$) and optical depth ($\tau$) derived from the Comptonization modelling. The DAML fit (black dashed line) indicates an approximately flat distribution, while the SWB solution (red curve) suggests a weak anti-correlation between $kT_{\rm e}$ and $\tau$ with slope $-0.005^{+0.022}_{-0.019}$, Pearson $r  = -0.109^{+0.622}_{-0.435}$ and Spearman $r = -0.086^{+0.457}_{-0.457}$.

Figure~\ref{fig:corona_ga_kt} shows the relation between the coronal electron temperature ($kT_{\rm e}$) and photon index ($\Gam$) derived from the \texttt{nthComp} model. The data span approximately $20~{\rm keV} \lesssim kT_{\rm e} \lesssim 120~{\rm keV}$ and $1.5 \lesssim \Gamma \lesssim 2.0$. Overlaid theoretical curves corresponding to constant optical depths indicate that most sources occupy the region bounded by $\tau \simeq 3-6$. The majority of objects cluster around $\Gamma \sim 1.7-1.9$, despite covering nearly an order of magnitude in coronal temperature. Most sources are consistent with moderately optically thick coronae ($\tau \sim 3-5$), while no objects occupy the region corresponding to extremely high temperatures ($kT_{\rm e} \gtrsim 200$ keV) or very low optical depths. The derived coronal parameters therefore occupy a relatively restricted region of the $kT_{\rm e}-\Gam$ parameter space.

We present the variation of the coronal optical depth ($\tau$) as a function of Eddington ratio ($\eddr$), color-coded by the best-fit value of $kT_{\rm e}$ for each Seyfert galaxy in our sample, as shown in Figure~\ref{fig:corona_tau_edd_kt}. The optical depths derived from the thermal Comptonization modelling span a relatively narrow range of $\tau \simeq 2.5-6$, with most sources concentrated around $\tau \sim 3-5$.

A Bayesian linear regression yields a slope of $\beta=0.09\pm0.52$, indicating no statistically significant dependence of optical depth on Eddington ratio. The skewed-bootstrap analysis similarly yields a weak correlation coefficient of $\rho_{\rm boot}\simeq0.35$, suggesting that any underlying trend is weak compared to the observed scatter. 
The NLS1 galaxies are generally located at the higher end of the optical-depth distribution ($\tau \sim 4-5$), whereas the broad-line Seyfert galaxies span a broader range of values. However, substantial overlap exists between the two populations, and no clear separation is observed.

\begin{figure}
\centering
\includegraphics[width=0.98\linewidth]{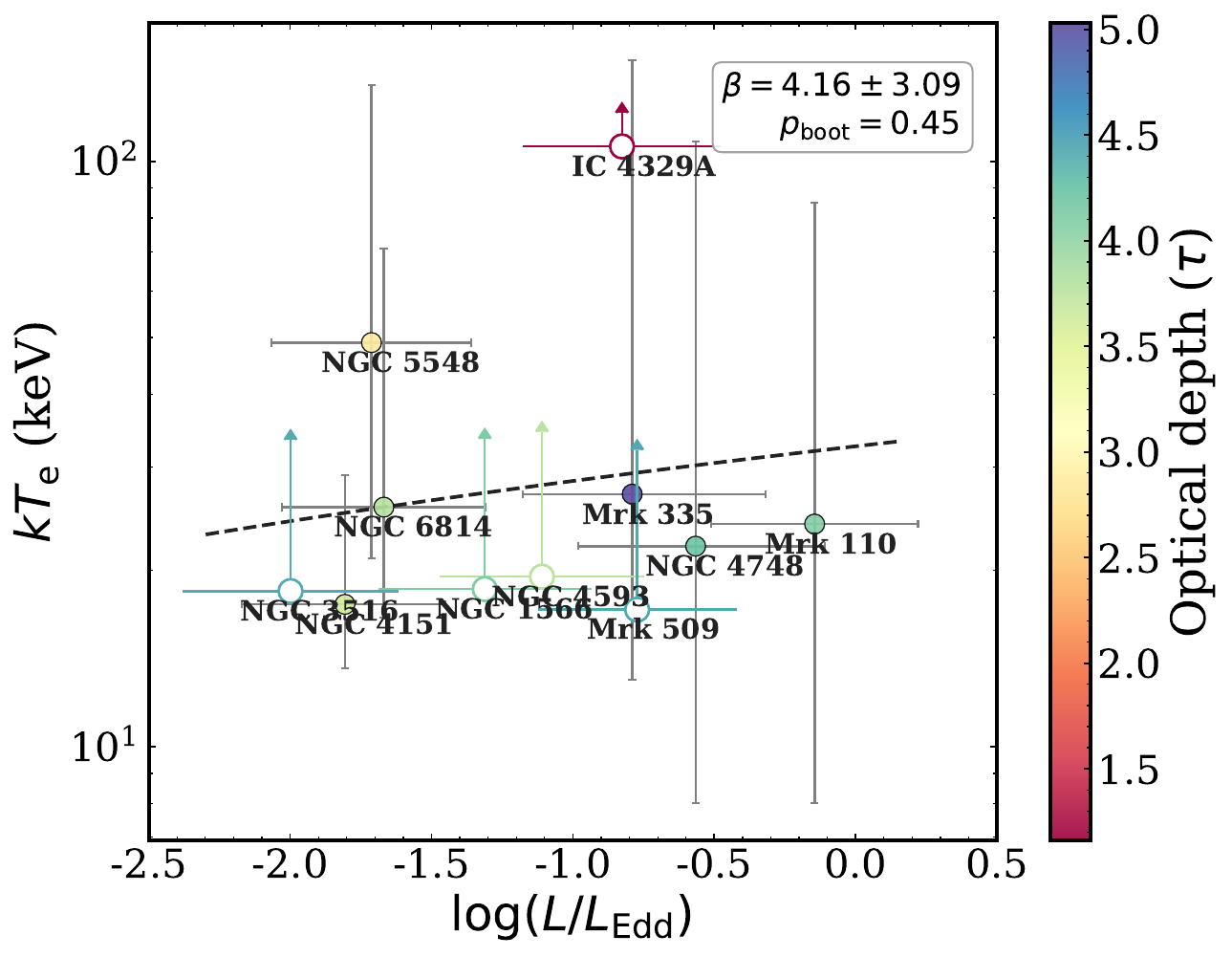}
\caption{Coronal electron temperature $(kT_{\rm e})$ as a function of Eddington ratio $(L/L_{\rm Edd})$ for the full sample. The electron temperature is obtained from the \texttt{nthComp} spectral fits, while the optical depth $(\tau)$ is derived using the fitted electron temperature $(kT_{\rm e})$ and photon index $(\Gam)$. Data points are colour-coded according to the corresponding optical depth.}
\label{fig:corona_kte_ledd_comp}
\end{figure}

\section{Discussion}
\label{sec:discussion}

In this study, we present the results of three different X-ray spectral fits -- a baseline model, a reflection model, and a Comptonization model to a sample of 12 Seyfert 1 galaxies. Furthermore, we report the findings from our analysis of the relationships between the spectral parameters of active galactic nuclei (AGN), their intrinsic luminosity, corona-related parameters, and accretion parameters. We focused particularly on the relationships between the photon index ($\Gam$), the high-energy cutoff ($E_{\rm cut}$),  the X-ray luminosity ($L_{2-10\,\mathrm{keV}}$), black-hole mass ($M_{\rm BH}$), and the Eddington ratio ($\eddr$). We compared the results obtained from three different spectral fits to check whether the observed relationships depend on the adopted X-ray continuum model. Because the observed X-ray continuum is governed by the physical conditions of the hot corona and can be modified by reflection and other spectral components, the inferred spectral parameters may depend on the adopted spectral model. To assess the robustness of the observed trends, we employ two independent regression methods that account for measurement uncertainties and asymmetric errors, complemented by Pearson and Spearman correlation analyses to evaluate the strength and statistical significance of the relationships. We then interpret the results in the context of coronal heating and cooling processes and possible changes in coronal properties with accretion rate, while also considering the influence of spectral modelling and the limitations imposed by our small sample size.

The spectral fitting results show that the photon index ($\Gam$) varies among the Baseline, Reflection, and Comptonization models (see Figure~\ref{fig:gama_lumin_flux_compare}), indicating that the adopted spectral description influences the inferred continuum slope. The Baseline model gives $\Gam$ values in the range 1.27–1.98(see Table~\ref{tab:baseline}), while the Reflection model yields values between 1.64 and 2.12 (see Table~\ref{tab:reflection}), and the Comptonization model gives values between 1.38 and 1.93 (see Table ~\ref{tab:comptonization}). For example, NGC 4748 has a relatively steep spectrum in the Reflection model ($\Gamma=2.12$), whereas NGC 4151 shows a harder spectrum in this model ($\Gamma=1.78$). These differences may arise because the Reflection model accounts for radiation reprocessed by the accretion disc, while the Comptonization model describes the scattering of seed photons by energetic electrons in the hot corona \citep{Haardt1991,Haardt1993, Garcia2013}. The estimated $2-10$ keV luminosities are generally similar across the three models for most sources, suggesting that the inferred luminosity is comparatively robust against the choice of spectral description. However, larger differences occur for some objects, such as NGC 4151, for which the Reflection-model luminosity is lower than that obtained from the Baseline and Comptonization models. This indicates that the treatment of reflection can affect the estimated continuum luminosity in individual sources. Nevertheless, differences in $\Gam$ and luminosity alone are insufficient to establish which model provides the best representation of the data; this requires a comparison of fit statistics, residuals, and, where appropriate, model-selection criteria.

In Section \ref{sec:modelselection}, we presented a comparative analysis of the models, which demonstrates that for several bright, reflection-dominated sources (Mrk~509, NGC~6814, NGC~4748, Mrk~110, NGC~1566, NGC~4151), the inclusion of a reflection component is essential. For these sources, the standard `power-law' model had inadvertently incorporated the curvature of the `reflection hump' into the photon index ($\Gamma$). The reflection model corrects this error, reduces the intrinsic scatter, and brings the relationship into alignment with the results expected in the existing literature.

In Section~\ref{sec:pho_ledd}, we present the results of a study on the correlation between the X-ray photon index ($\Gam$) and the Eddington ratio ($\eddr$) for three different model fits. This relationship provides an important observational indicator regarding the connection between the radiation emitted from the accretion disc and the emission processes occurring in the corona of AGN. In our study, we observed a weak positive correlation between the photon index and the Eddington ratio, derived from the reflection model with a Pearson correlation coefficient of $r=0.361$ ($p=0.249$) and a Spearman rank correlation coefficient of $\rho=0.378$ ($p=0.225$). Neither test indicates a statistically significant correlation. 
In contrast, the baseline model yields $r=-0.131$ ($p=0.686$) and $\rho=-0.151$ ($p=0.640$), while the Comptonization model gives $r=-0.100$ ($p=0.756$) and $\rho=-0.182$ ($p=0.572$). Thus, the correlation analysis reveals a weak positive tendency only for the reflection fits, whereas the other two models show weak negative correlation. These results indicate that the direction and apparent strength of the relationship depend, at least in part, on the adopted spectral model. However, the correlation tests alone do not establish a statistically significant dependence of the photon index on the Eddington ratio.

Most of the previous investigations have reported positive correlations between the X-ray photon index and the accretion rate in AGNs. \citet{Shemmer2008} identified a significant relationship between the hard X-ray photon index and normalized accretion rate in radio-quiet AGNs, while \citet{Brightman2013} obtained $\Gamma=(0.32\pm0.05)\leddr+(2.27\pm0.06)$ for X-ray-selected AGNs in the COSMOS and Extended Chandra Deep Field-South surveys. Positive slopes were also reported by \citet{Risaliti2009}, with a value of approximately 0.6, and \citet{Fanali2013}, with a value of approximately 0.25, for the dependence on $\lambda_{\rm Edd}$. In our analysis, the reflection model yields a weak positive correlation between $\Gamma_{\rm X}$ and $\lambda_{\rm Edd}$, whereas the baseline and Comptonization models show nearly flat trends. The corresponding Pearson and Spearman correlation tests do not indicate statistically significant correlations, suggesting that the observed positive trend is not sufficiently strong to establish a robust dependence in our sample. In contrast, some studies, such as \citet{Trakhtenbrot2017}, have reported a considerably weaker dependence, with a slope of approximately 0.15, based on the analysis of Swift/BAT AGNs using more sophisticated spectral modelling. The weak positive correlation obtained with our reflection model is qualitatively consistent with the general trend reported in these studies. Nevertheless, the lack of statistical significance in both the Pearson and Spearman tests, together with the nearly flat relations obtained for the baseline and Comptonization models, prevents us from claiming that our sample independently confirms a significant $\Gamma_{\rm X}-\lambda_{\rm Edd}$ correlation.

The physical interpretation of a strong positive $\Gam-\eddr$ relationship is generally associated with thermal Comptonization in a hot corona. In this framework, seed photons primarily supplied by the accretion disc gain energy through inverse-Compton scattering by hot coronal electrons, which produces the observed hard X-ray continuum. An increase in soft-photon luminosity relative to the coronal heating power can accelerate Compton cooling, reduce the electron temperature and/or the Compton amplification factor, and produce a steep X-ray spectrum. In our context, having a combination of both NLS1 and BLS1 sources, one would have conventionally expected a positive ($\Gamma - \lambda_{\rm Edd}$), replicating the spectral state transitions observed in stellar-mass black hole X-ray binaries (BHXRBs).

In the standard accretion paradigm, a transition from a low-accretion BLS1 regime ($\lambda_{\rm Edd} < 0.1$) to a high-accretion NLS1 regime ($0.1 \lesssim \lambda_{\rm Edd} \sim 1$) is expected to be accompanied by considerable cooling of the hot corona due to an increased influx of soft photons from the accretion disc, resulting in a significantly steeper X-ray spectrum (with $\Gamma \gtrsim 2.2$). Interestingly, despite our NLS1 sources occupying a high sub-Eddington accretion regime (with $\lambda _{\rm Edd}$ up to 0.628)$-$ where an enhanced flux of soft photons from the disc is expected to efficiently cool the hot coronal electrons via inverse-Comptonization, the observed X-ray photon indices remain remarkably flat $[\Gamma \sim (1.6-2.0) ]$, with no prominent spectral steepening. This closely resembles the low-Eddington BLS1 baseline, with both subsets exhibiting considerable overlap in their photon index distributions. This lack of spectral steepening appears to indicate that the Compton $y$-parameter of the core remains largely unaffected or is decoupled to/from variations in the accretion rate within this transitional regime, plausibly implying that the physical state of the X-ray corona and consequently its spectral shape $-$ is not necessarily governed solely by accretion rate in this sample, in contrast to the typical BHXRB state transitions. This marks a potential departure from the simple, single-parameter AGN--XRB state analogy solely based on mass accretion rate, and instead points toward  additional coronal heating mechanisms $-$ plausibly involving magnetic energy dissipation and transport within a potentially self-regulated magnetically dominated corona. Such scenarios regarding the magnetically heated corona has been previously discussed in the literature \citep[e.g.][]{Merloni2001,Liu2002, Uzdensky2008, Cheng2020}.

On the other hand, we also observe a weak correlation between $\Gam-\log L_{2-10}$ in all three spectral models. For the baseline model, Pearson's $r=-0.073$ $p=0.821$ and Spearman's $\rho=-0.028$ ($p=0.931$); the corresponding values are $r=-0.085$ ($p=0.794$) and $\rho=-0.077$ ($p=0.812$) for the reflection model, and $r=-0.094$ ($p=0.771$) and $\rho=-0.119$ ($p=0.713$) for the Comptonization model. These results provide no evidence for a systematic correlation between photon index and X-ray luminosity over the sampled range. The $\Gam-\log M_{\rm BH}$ relation is also statistically insignificant in all three models. The baseline and Comptonization models show correlations consistent with zero, with Pearson coefficients of $0.050$ ($p=0.878$) and $-0.002$ ($p=0.996$), respectively. The reflection model exhibits a stronger negative Pearson coefficient, $r=-0.554$ ($p=0.062$), although its Spearman coefficient is weaker, $\rho=-0.375$ ($p=0.230$). 
The present results do not identify black hole mass or X-ray luminosity as clear predictors of the photon index, although they do not exclude a physical influence of either parameter on coronal properties.


\begin{figure}
\centering
\includegraphics[width=\linewidth]{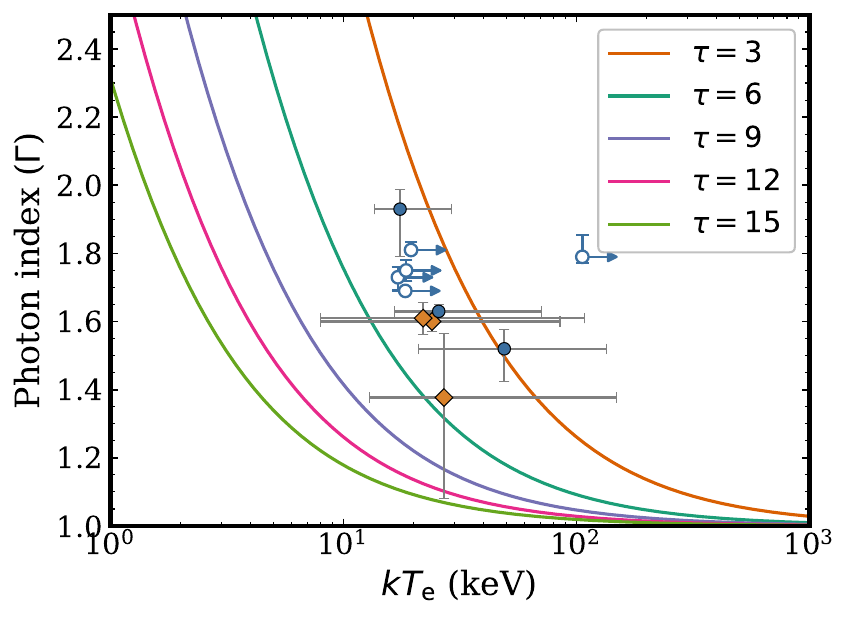}
\caption{Electron temperature ($kT_{\rm e}$) versus photon index ($\Gamma$) obtained from the \texttt{nthComp} spectral fits. Solid coloured curves represent lines of constant coronal optical depth ($\tau$), calculated using equation~(\ref{eq_op_pho}).}
\label{fig:corona_ga_kt}
\end{figure}

In Section ~\ref{sec:corona_high_cut}, we discuss the result that the high-energy cutoff ($E_{\rm cut}$) provides an important observational constraint on the thermal properties of the X-ray-emitting corona and the physical processes governing coronal heating and cooling. In the present sample, the bootstrap analysis yields weak positive correlations between $E_{\rm cut}$ and the Eddington ratio ($r_{\rm boot}\simeq0.38$) and between $E_{\rm cut}$ and the X-ray luminosity ($r_{\rm boot}\simeq0.37$), whereas the $E_{\rm cut}-M_{\rm BH}$ relation is essentially flat ($r_{\rm boot}\simeq0.03$). The magnitudes of these coefficients indicate weak positive correlation with the accretion-related quantities and a negligible linear correlation with black hole mass.

\citet{Dadina2008}, using BeppoSAX observations of Seyfert galaxies, established an important reference for the distribution of AGN cutoff energies. Subsequent studies using INTEGRAL and Swift/BAT expanded the number of sources with measured high-energy curvature, while NuSTAR improved the ability to constrain the intrinsic continuum separately from the reflection component. \citet{Fabian2015} highlighted the importance of accounting for reflection when estimating coronal temperatures and discussed the proximity of some AGN coronae to the theoretical electron–positron pair-production boundary. These studies emphasise that the inferred cutoff energy depends on the adopted spectral prescription, energy coverage and treatment of reflection, all of which can influence the strength and significance of correlations involving $E_{\rm cut}$.

In our analysis, we observe that the $E_{\rm cut}-\eddr$ relation is notable because its positive coefficient ($r_{\rm boot}\simeq0.38$) differs from the behaviour commonly expected from disc–corona cooling arguments. In a thermal Comptonizing plasma, the cutoff energy is related to the electron temperature, although the conversion depends on the optical depth and geometry of the corona. If the disc seed-photon luminosity increases relative to the coronal heating power, enhanced inverse-Compton cooling is expected to reduce the equilibrium electron temperature and generally lower the cutoff energy. \cite{Ricci2018}, analysing the Swift/BAT AGN sample, reported median cutoff energies of approximately $160\pm41$ keV for sources with $\eddr>0.1$ and $370\pm51$ keV for sources with $\eddr<0.1$, consistent with cooler coronae in the higher-accretion-rate population. Our positive coefficient differs in direction from this population-level trend. 
We find the positive $E_{\rm cut}-L_{2-10}$ coefficient ($r_{\rm boot}\simeq0.37$) suggests only a weak correlation. 

The two relations are dependent on each other, because the Eddington ratio is derived from bolometric luminosity and black hole mass, and the X-ray luminosity may contribute to the bolometric luminosity estimate. Their similar coefficients could therefore partly reflect shared luminosity information rather than two distinct physical dependencies. Moreover, $L_{\rm 2-10}$ is not a direct measure of coronal heating power, as it depends on the accretion rate, radiative efficiency, bolometric correction and fraction of accretion power emitted in the X-ray band. 

On the other hand, the $E_{\rm cut}-M_{\rm BH}$ coefficient ($r_{\rm boot}\simeq0.03$) is consistent with a negligible linear relationship in the current sample. This result agrees qualitatively with the absence of a significant mass dependence reported by \citet{Rani2019} and \citet{Tortosa2018} in comparatively small NuSTAR samples. However, a coefficient close to zero does not prove that the properties of the corona are independent of the black hole's mass. The cutoff energy may depend more directly on factors such as the balance between coronal heating and Compton cooling, optical depth, geometry, and the compactness of the emitting region, rather than solely on the mass of the black hole.

\begin{figure}
\centering
\includegraphics[width=\linewidth]{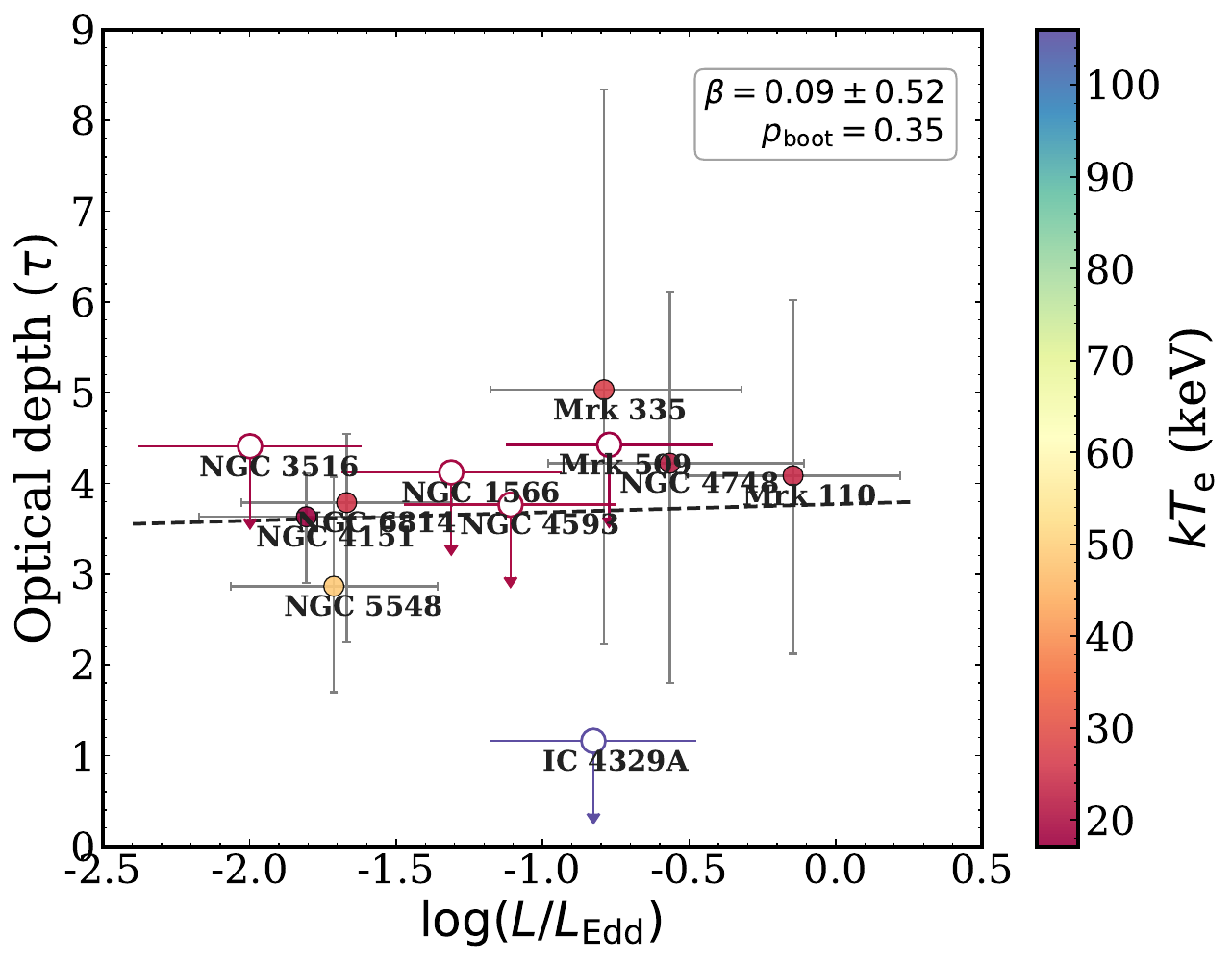}
\caption{Optical depth of the coronal plasma $(\tau)$ as a function of Eddington ratio $(\eddr)$ for the full sample. The optical depth is derived from the electron temperature $(kT_{\rm e})$ and photon index $(\Gam)$ obtained from the \texttt{nthComp} spectral fits. Data points are colour-coded according to the fitted coronal electron temperature.}
\label{fig:corona_tau_edd_kt}
\end{figure}


In Section~\ref{sec:coronal_prop}, we examined the results for the electron temperature ($kT_{\rm e}$) derived for our sample, which span the range $\sim20$–$120$ keV, with the optical depth ($\tau$) typically falling between $\sim3$ and $5$. As illustrated in Figure~\ref{fig:corona_ga_kt}, the sources in the $kT_{\rm e}$–$\Gamma$ plane generally follow constant $\tau$ curves corresponding to $\tau$ values in the range of $\sim3$–$6$.  This distribution reflects the combined influence of electron temperature and optical depth on the Comptonized continuum, and it is broadly consistent with the diversity of coronal properties observed in Seyfert galaxies \citep{Ricci2018}.  According to the theory of thermal Comptonization, the high-energy cut-off is typically a few times $kT_{\rm e}$; however, its exact value depends on the geometry of the corona, the optical depth, and the spectral model applied \citep{Sunyaev1980, Petrucci2001}. Consequently, cut-off energies derived from phenomenological models cannot be directly interchanged with the temperatures obtained from physical Comptonization fits. 

The distribution shown in Figure ~\ref{fig:corona_ga_kt} indicates that there may exist a strong correlation between  $kT_{\rm e}$, $\tau$, and $\Gamma$ during spectral fitting. However, in Figure \ref{fig:tau_tem_corona}, we observe a slight negative curvature for the BWS fit. Similarly, \citet{Tortosa2018} found significant anticorrelations between electron temperature and optical depth in 19 Seyfert galaxies, with Spearman coefficients of $\rho=-0.88$ ($p=0.004$) for slab geometry and $\rho=-0.63$ ($p=0.02$) for spherical geometry. None of the parameters showed any statistically significant correlation with either the black hole mass or the Eddington ratio. Furthermore, estimates of optical depth depend on the assumed geometry and modelling conventions; thus, the values we obtained reflect the specific framework we adopted, rather than establishing any universal characteristic of Seyfert coronae.

Figure~$\ref{fig:corona_ecut_multi}$ shows weak positive bootstrap correlations of $E_{\rm cut}$ with the Eddington ratio ($r_{\rm boot}\simeq0.38$) and X-ray luminosity ($r_{\rm boot}\simeq0.37$), whereas its relationship with black hole mass is negligible ($r_{\rm boot}\simeq0.03$). 
The weak $kT_{\rm e}$–$\eddr$ relationship need not contradict the positive $E_{\rm cut}$–$\eddr$ trend, as the two quantities respond differently to spectral curvature, energy coverage, parameter covariance, and the adopted continuum methods. Although an increased supply of disc seed photons can enhance inverse-Compton cooling and lower the coronal temperature, this expectation assumes comparable heating rates and geometry. However, changes in
the heating-to-cooling ratio, optical depth or coronal geometry can complicate this expected trend.  
The present findings therefore do not establish a clear dependence of coronal temperature on accretion rate.


The relationships between coronal electron temperature ($kT_{\rm e}$), optical depth ($\tau$) and Eddington ratio ($\eddr$) provide a means of investigating accretion-dependent changes in coronal properties. As shown in Fig.~$\ref{fig:corona_kte_ledd_comp}$, the fitted $kT_{\rm e}$–$\leddr$ relation has a slope of $\beta_{kT_{\rm e}}=4.16\pm3.09$, with a bootstrap correlation coefficient of $\rho_{\rm boot}=0.45$. In Figure~\ref{fig:corona_tau_edd_kt} the relation $\tau$ - $\leddr$ yields $\beta_{\tau}=0.09\pm0.52$ and $\rho_{\rm boot}=0.35$. Although both coefficients suggest weak-to-moderate positive associations, the large slope uncertainties do not establish robust linear dependencies. In particular, the positive temperature slope does not provide compelling evidence for hotter coronae at higher accretion rates, while the optical-depth relation is consistent with no measurable trend.
These results can be interpreted in the context of the two-phase disc–corona model \citep{Haardt1991, Haardt1993}, in which coronal heating competes with inverse-Compton cooling by soft seed photons from the accretion disc. An increased seed-photon supply can lower $kT_{\rm e}$ if the heating rate, geometry and optical depth remain comparable; however, variations in these quantities can modify the expected response. Moreover, the photon index $\Gamma$ depends jointly on temperature, optical depth and the disc–corona coupling, allowing similar spectral slopes to arise from different plasma conditions. This provides a plausible explanation for the weak $kT_{\rm e}$–$\eddr$ and $\tau$–$\eddr$ trends alongside the weak positive $\Gamma$–$\eddr$ relation obtained for the reflection model (Fig.~$\ref{fig:compare_ph_ed}$). The observed trends therefore do not independently establish a particular coronal heating or cooling mechanism.

\section{Summary \& Conclusions}
\label{sec:sum_con}
We analysed 12 Type-1 Seyfert galaxies using \textit{AstroSat} SXT+LAXPC data. These included four NLS1s and eight broad-line Sy1/1.5 galaxies. We employed three different models: an absorbed power law plus blackbody, a self-consistent reflection model, and a thermal Comptonization model. Using these three models, we determined the photon index ($\Gamma$) and the 2–10 keV intrinsic luminosity. The nested F-test indicated that the reflection model is essential for the majority of the sources; therefore, we adopted it as the fiducial model. Subsequently, we calculated the Eddington ratio ($\eddr$) by combining $\Gamma$ and $L_{2-10}$ with the black hole mass. The values ranged from 0.008 to 0.628. We examined the relationships of $\Gamma$ with $\eddr$, $L_{2-10}$, and $M_{\rm BH}$. Additionally, we investigated the relationship of $\eddr$ with coronal optical depth and coronal temperature.

Our main findings are
\begin{enumerate}
\item The reflection model provided the best fit; it reduced scatter and shifted the $\Gamma-\eddr$ relationship in the direction expected from the literature.
\item No strong correlation was found between $\Gamma$ and $\eddr$ (or $L_{2-10}$); however, the $\Gamma-M_{\rm BH}$ relationship approached the threshold of statistical significance.
\item This limitation stems from the small sample size, the range of masses, and the use of a constant bolometric correction. 
\item Broadband spectral decomposition is essential; for instance, in the case of NGC 4151, employing a reflection model normalises the anomalous photon index of the baseline model.
\item The coronal optical depth ($\tau \simeq 2.87-5.02$) aligns with findings from larger NuSTAR samples. However, no clear correlation was observed between $kT_e$ or $\tau$ and $\eddr$, as half of the sources yielded only lower limits.

\item Our findings suggest that the accretion rate may not be the sole primary factor governing the spectral evolution of the corona in our sources, marking a potential departure from the simple, single parameter AGN$-$XRB state analogy. Instead, it points toward addition coronal heating mechanisms $-$  plausibly involving magnetic energy dissipation and transport within a self-regulated and self-stabilized magnetically dominated corona $-$ resulting in shaping the X-ray continuum.

\end{enumerate}

\section*{Acknowledgements}
This work made use of data obtained through the \textit{AstroSat}
mission of the Indian Space Research Organisation (ISRO), archived at
the Indian Space Science Data Centre (ISSDC).  The SXT data were
analysed using software provided by the SXT Payload Operations Centre
at TIFR, Mumbai.  The LAXPC data analysis software (\texttt{laxpcsoft})
was provided by the LAXPC Payload Operations Centre, also at TIFR.
The spectral fitting was performed with \textsc{xspec}~v12.11.1
\citep{Arnaud1996}, distributed as part of the NASA/GSFC HEASoft
package.  
We acknowledge the NASA/IPAC Extragalactic Database (NED)
for source position and redshift information, and the HEASoft/FTOOLS
and CALDB teams for software support. SG and TS acknowledge the `Visiting Associateship Program' of IUCAA Pune. MH acknowledges the Junior Research Fellowship offered by the University of North Bengal.

\section*{Data Availability}

In this research, we used data from SXT and LAXPC onboard the \textit{Astro}Sat Mission of the Indian Space Research Organisation (ISRO), archived at the Indian Space Science Data Centre.  Links are --
\textit{Astro}Sat data - (\href{https://www.issdc.gov.in/}{ISSDC}, \url{https://astrobrowse.issdc.gov.in/astro_archive/archive/Home.jsp}).



\bibliographystyle{mnras}
\bibliography{photon_index_edd} 








\bsp	
\label{lastpage}
\end{document}

%% file: tab_obslog.tex
\begin{table*}
\centering
\caption{Observation log for the 12 Seyfert galaxies in our sample.}
\label{tab_obslog}
\small
\renewcommand{\arraystretch}{2.1}
\resizebox{\linewidth}{!}{%
\begin{tabular}{c l l c c c c c c c c}
\toprule
\multirow{2}{*}{Sl. no} & \multirow{2}{*}{Object Name} & \multirow{2}{*}{Type} &
\multirow{2}{*}{Redshift} & \multirow{2}{*}{\shortstack{$N_H$\\($10^{20}$ cm$^{-2}$)}} &
\multirow{2}{*}{Observation Id} & \multirow{2}{*}{\shortstack{Date of Obs.\\yyyy-mm-dd}} &
\multicolumn{2}{c}{SXT (0.3--7 keV)} & \multicolumn{2}{c}{LAXPC (3--20 keV)} \\
\cmidrule(lr){8-9} \cmidrule(lr){10-11}
 & & & & & & & \shortstack{Exposure time\\(ks)} & \shortstack{Count rate\\(counts/s)} &
 \shortstack{Exposure time\\(ks)} & \shortstack{Count Rate\\(counts/s)} \\
\midrule
1  & Mrk 110       & NLS1  & 0.0353 & 1.27 & 9000001230 & 2017 May 18       & 16.83 & $0.62 \pm 0.006$  & 35.43  & $6.91 \pm 0.040$  \\
2  & REJ 1034+396  & NLS1  & 0.0423 & 1.47 & 9000000424 & 2016 Apr 21--22   & 42.68 & $0.12 \pm 0.002$  & 67.30  & $0.63 \pm 0.015$  \\
3  & NGC 4748      & NLS1  & 0.0146 & 3.54 & 9000001226 & 2017 May 15--16   & 56.78 & $0.20 \pm 0.002$  & 42.69  & $2.26 \pm 0.037$  \\
4  & Mrk 335       & NLS1  & 0.0258 & 3.35 & 9000001700 & 2017 Nov 18       & 15.75 & $0.04 \pm 0.003$ & 24.66  & $1.41 \pm 0.045$  \\ 
5  & Mrk 509       & BLS1   & 0.0344 & 3.95 & 9000002348 & 2018 Sep 8--9     & 24.30 & $1.20 \pm 0.007$  & 28.07  & $7.46 \pm 0.036$  \\
6  & NGC 4593      & BLS1   & 0.0090 & 1.70 & 9000000540 & 2016 Jul 14--18   & 52.01 & $0.48 \pm 0.003$  & 146.70 & $4.45 \pm 0.032$  \\
7 & NGC 5548      & BLS1   & 0.0172 & 1.55 & 9000001966 & 2018 Mar 7--8     & 23.24 & $0.09 \pm 0.003$  & 33.91  & $2.15 \pm 0.033$  \\ 
8  & NGC 3516      & BLS1   & 0.0088 & 3.08 & 9000001838 & 2018 Jan 11       & 20.24 & $0.10 \pm 0.003$  & 59.05  & $2.55 \pm 0.027$  \\
9 & IC 4329A      & BLS1.5 & 0.0161 & 4.10 & 9000001006 & 2017 Feb 3--4     & 26.12 & $1.15 \pm 0.007$  & 45.03  & $17.83 \pm 0.042$ \\
10 & NGC 1566      & BLS1.5 & 0.0050 & 7.19 & 9000002296 & 2018 Aug 10--11   & 23.25 & $0.63 \pm 0.006$  & 52.77  & $5.24 \pm 0.041$  \\
11 & NGC 6814      & BLS1.5 & 0.0052 & 8.42 & 9000003140 & 2019 Sep 1--5     & 89.90 & $0.63 \pm 0.031$  & 108.50 & $7.95 \pm 0.031$  \\
12 & NGC 4151      & BLS1.5 & 0.0033 & 2.10 & 9000001086 & 2017 Mar 16--18   & 31.59 & $0.18 \pm 0.003$  & 47.18  & $15.06 \pm 0.040$ \\

\bottomrule
\end{tabular}
}
\end{table*}

%% file: tab_baseline.tex
\begin{table*}
  \centering
  \caption{X-ray spectral parameters from joint AstroSat SXT+LAXPC fitting
           with the baseline model \textsc{const\,$\times$\,TBabs\,$\times$\,zTBabs\,$\times$\,zxipcf\,$\times\,$(zpowerlaw+bbody)}.
           Columns:
           (2) Source;
           (3) Cross-normalisation constant ($C_{\rm SXT/LAXPC}$);
           (4) Intrinsic column density ($\log N_{H}^{\rm int}$;\,cm$^{-2}$);
           (5) Partial-covering ionised absorber column density ($(10^{22}\,\text{cm}^{-2})$;
           (6) Ionization parameter $(\text{log}_{10}{\xi};\,\text{erg}\,\text{cm}\,\text{s}^{-1})$;
           (7) Covering Fraction (CF);
           (8) Photon index ($\Gamma$) of power-law continuum;
           (9) Power-law Normalization $(N_{zpo};\,10^{-3}\, $,\,photons\,$\text{keV}^{-1}$\,$\text{cm}^{-2}$\,at 1 keV);
           (10) Soft excess blackbody temperature ($kT_{\rm bb}$; \,eV);
           (11) Blackbody normalization ($10^{-4}\,N_{bb}$);
           (12) Unabsorbed 2--10\,keV flux ($10^{-11}$\,erg\,cm$^{-2}$\,s$^{-1}$);
           (13) Intrinsic X-ray (2--10\,keV) luminosity ($L_{2-10}$);
           (14) $\chi^2$/dof;
           All errors at 90\% confidence. A '---' denotes non-detection or unconstrained parameter.}
  \label{tab:baseline}
  \small
  \renewcommand{\arraystretch}{2.1}
  \resizebox{\linewidth}{!}{%
  \begin{tabular}{%
    lccccccccccccc}
    \toprule
    \textbf{Sl.\,no} &
    \textbf{Source} &
    $\boldsymbol{C_{\rm SXT/LAXPC}}$ &
    $\boldsymbol{\nH^{\rm int}}$ &
    $\boldsymbol{\nH^{\rm W}}$ &
    $\boldsymbol{\text{log}\xi}$ &
    $\boldsymbol{\text{CF}}$ &
    $\boldsymbol{\Gamma}$ &
    $\boldsymbol{N_{zpo}}$ &
    $\boldsymbol{kT_{\rm bb}}$ &
    $\boldsymbol{N_{bb}}$ &
    $\boldsymbol{F_{2-10}}$ &
    $L_{(2--10)}$&
    $\boldsymbol{\chi^2/}$dof \\
    &&&($10^{21}\,\text{cm}^{-2}$)&$(10^{22}\,\text{cm}^{-2})$&&&&($10^{-3}$)&(eV)&($10^{-4}$)&$10^{-11}$&($10^{43}\,\text{erg}\,\text{s}^{-1})$&\\
    \midrule
    1  & Mrk\,110      & $1.01^{+0.031}_{-0.037}$ & $<0.03$ & --- & --- & --- & $1.54^{+0.017}_{-0.041}$ & $7.76^{+0.035}_{-0.062}$ & $215^{+12}_{-14}$ & $1.37^{+0.200}_{-0.107}$ & $3.86^{+0.141}_{-0.137}$ & $10.97^{+0.391}_{-0.382}$ & 457.52/287 \\
    2  & RE\,J1034+396 & $1.33^{+0.170}_{-0.014}$ & $<0.08$ & --- & --- & --- & $1.8\pm0.087$ & $1.10\pm0.009$ & $103\pm3$ & $1.50^{+0.010}_{-0.973}$ & $0.33^{+0.025}_{-0.034}$ & $1.36^{+0.121}_{-0.115}$ & 217/147 \\
    3  & NGC\,4748     & $1.37^{+0.112}_{-0.059}$ & --- & --- & --- & --- & $1.59^{+0.032}_{-0.070}$ & $1.95^{+0.076}_{-0.222}$ & $178^{+6}_{-4}$ & $0.98^{+0.065}_{-0.069}$ & $0.91^{+0.054}_{-0.034}$ & $0.43\pm0.025$ & 462.29/264 \\
    4 & Mrk\,335      & $0.65^{+0.225}_{-0.152}$ & $0.44^{+1.382}_{-0.406}$ & $12.475^{+8.787}_{-7.357}$ & $1.91^{+0.795}_{-0.027}$ & $0.98^{+0.017}_{-0.050}$ & $1.27^{+0.398}_{-0.493}$ & $1.01^{+1.209}_{-0.326}$ & $239^{+73}_{-12}$ & $4.45^{+2.800}_{-1.840}$ & $0.95^{+0.050}_{-0.252}$ & $1.45^{+0.978}_{-0.404}$ & 91/83 \\ 
    5  & Mrk\,509      & $0.88^{+0.028}_{-0.039}$ & $<0.020$ & --- & --- & --- & $1.72^{0.030}_{-0.031}$ & $14.81^{0.498}_{0.407}$ & $129\pm7$ & $2.19^{+0.205}_{-0.124}$ & $5.61^{+0.117}_{-0.118}$ & $15.20^{+0.155}_{-0.153}$ & 405.12/333 \\
    6  & NGC\,4593     & $1.09^{+0.046}_{-0.044}$ & $<0.004$ & --- & --- & --- & $1.80\pm0.024$ & $7.61^{+0.163}_{-0.109}$ & $70.04^{+8}_{-13}$ & $3.23^{+0.163}_{-0.290}$ & $2.66^{+0.071}_{-0.070}$ & $0.49^{+0.013}_{-0.012}$ & 448.70/358 \\
    7  & NGC\,5548     & $0.97^{+0.096}_{-0.085}$ & $4.34^{+1.205}_{-0.539}$ & --- & --- & --- & $1.41^{+0.075}_{-0.053}$ & $2.00^{+0.203}_{-0.156}$ & $67^{+10}_{-7}$ & $16.34^{+16.617}_{-10.852}$ & $1.26^{+0.087}_{-0.089}$ & $0.83^{+0.057}_{-0.059}$  & 213.53/158 \\
    8  & NGC\,3516     & $1.03^{+0.090}_{-0.080}$ & $13.31^{+2.474}_{-1.997}$ & --- & --- & ---- & $1.71^{+0.110}_{-0.080}$ & $4.185^{+0.233}_{-1.179}$ & $78^{+3}_{-5}$ & $200^{+16}_{-13}$ & $1.59^{+0.126}_{-0.110}$ & $0.27^{+0.021}_{-0.021}$ & 148.57/131 \\
    9 & IC\,4329A     & $1.04^{+0.0432}_{-0.017}$ & $2.20^{+0.226}_{-0.428}$ & $1.08^{+0.194}_{-0.255}$ & $0.41^{+0.143}_{-0.300}$ & $0.65^{+0.046}_{-0.084}$ & $1.79^{+0.031}_{-0.026}$ & $32.57^{+2.946}_{-2.056}$ & $376^{+37}_{-34}$ & $4.07^{+0.765}_{-0.366}$ & $12.08^{+0.316}_{-0.385}$ & $6.87^{+0.134}_{-0.135}$ & 444.01/418 \\
    
    10 & NGC\,1566     & $0.91^{+0.045}_{-0.031}$ & --- & --- & --- & --- & $1.71^{+0.022}_{-0.026}$ & $8.68^{+0.322}_{-0.287}$ & $267^{+12}_{-13}$ & $0.92^{+0.083}_{-0.136}$ & $3.50^{+0.129}_{-0.127}$ & $0.19^{+0.070}_{-0.069}$ & 329.21/288 \\
    11 & NGC\,6814     & $1.16^{+0.040}_{-0.038}$ & $<0.02$ & --- & --- & --- & $1.57\pm0.022$ & $7.99^{+0.284}_{-0.278}$ & $310^{+9}_{-8}$ & $1.57^{+0.096}_{-0.098}$ & $4.09^{+0.086}_{-0.084}$ & $2.46^{+0.049}_{-0.048}$ & 697/478 \\
    12 & NGC\,4151     & $1.22^{+0.067}_{-0.061}$ & $1.030^{+0.606}_{-0.270}$ & $43.89^{+5.420}_{-3.739}$ & $1.49^{+0.170}_{-0.164}$ & $0.96^{+0.006}_{-0.004}$ & $1.98^{+0.049}_{-0.074}$ & $74.75^{+9.957}_{-15.618}$ & $96^{+7}_{-5}$ & $25.28^{+23.207}_{-13.499}$ & $19.53^{+2.413}_{-3.722}$ & $0.47^{+0.058}_{-0.089}$ & 235.28/202 \\
    \bottomrule
  \end{tabular}%
  }
  \vspace{4pt}\\
  \begin{minipage}{0.97\linewidth}
    \footnotesize
    \textit{Notes.} $F_{2-10}$ is the unabsorbed (intrinsic) 2--10\,keV flux in units of
    $10^{-11}$\,erg\,cm$^{-2}$\,s$^{-1}$.
    $\log \nH^{\rm int}$ upper limits denote cases where the intrinsic column is
    not significantly detected above the Galactic column.

  \end{minipage}
\end{table*}

%% file: tab_reflection.tex
\begin{table*}
  \centering
  \caption{X-ray spectral parameters from joint AstroSat SXT+LAXPC fitting with the reflection model \textsc{const\,$\times$\,TBabs\,$\times$\,zTBabs\,$\times$\,zxipcf\,$\times\,$(zpowerlaw+bbody+xillver)}. Columns:(2) Source, 
  (3) Cross-normalisation constant ($C_{\rm SXT/LAXPC}$),
  (4) Intrinsic column density ($\log \nH^{\rm int}$, cm$^{-2}$),
  (5) Partial-covering ionised absorber column density ($10^{22}\,\text{cm}^{-2}$),
  (6) Ionization parameter $(\text{log}_{10}{\xi} \,\text{erg}\,\text{cm}\,\text{s}^{-1})$,
  (7) Covering Fraction (CF),
  (8) Photon index of the illuminating continuum ($\Gamma$),
  (9) Power-law Normalization $(N_{zpo};\,10^{-3}\, $\,photons\,$\text{keV}^{-1}$\,$\text{cm}^{-2}$\,at 1 keV),
  (10) Soft excess blackbody temperature ($kT_{\rm bb}$;\,eV),
  (11) Blackbody normalization ($N_{bb},\,10^{-4}$,
  (12) High-energy cutoff of the illuminating continuum ($E_{\rm cut}$;\,keV),
  (13) Reflection component normalization ($N_{\rm xillver}$;\,$10^{-4}$),
  (14) Unabsorbed 2--10\,keV flux ($10^{-11}$\,erg\,cm$^{-2}$\,s$^{-1}$),
  (15) Intrinsic X-ray (2--10\,keV) luminosity ($L_{2-10})$,
  (16) $\chi^2$/dof;
  All errors at $90\%$ confidence. A `---' denotes non-detection or an unconstrained parameter.}
  \label{tab:reflection}
  \small
  \renewcommand{\arraystretch}{2.1}
  \resizebox{\linewidth}{!}{%
  \begin{tabular}{%
  lccccccccccccccc}
    \toprule
    \textbf{Sl.\,no} &
    \textbf{Source} &
    $\boldsymbol{C_{\rm SXT/LAXPC}}$ &
    $\boldsymbol{\nH^{\rm int}}$ &
    $\boldsymbol{\nH^{\rm W}}$ &
    $\boldsymbol{\text{log}\xi}$ &
    $\boldsymbol{\text{CF}}$ &
    $\boldsymbol{\Gamma}$ &
    $\boldsymbol{N_{zpo}}$ &
    $\boldsymbol{kT_{\rm bb}}$ &
    $\boldsymbol{N_{bb}}$ &
    $\boldsymbol{E_{\rm cut}}$ &
    $\boldsymbol{N_{\rm xillver}}$ &
    $\boldsymbol{F_{2-10}}$ &
    $L_{(2--10)}$&
    $\boldsymbol{\chi^2/}$dof \\
    &&&($10^{21}\,\text{cm}^{-2}$)&$(10^{22}\,\text{cm}^{-2})$&&&&($10^{-3}$)& eV &($10^{-4}$)&keV&($10^{-4}$)&($10^{-11})$&($10^{43}\,\text{erg}\,\text{s}^{-1})$&\\
    \midrule
    1  & Mrk\,110      & $1.06^{+0.047}_{-0.053}$ & $<0.29$ & --- & --- & --- & $1.76\pm0.068$&$9.31^{+0.627}_{-0.504}$&$234^{+35}_{-23}$ & $0.82^{+0.168}_{-0.237}$ & $99.79^{+46.898}_{-26.897}$ & $2.73^{+0.896}_{-0.278}$ & $3.645^{+0.155}_{-0.157}$ & $9.87^{+0.582}_{-0.413}$ & 402/285 \\
    2  & RE\,J1034+396 & $1.33^{+0.129}_{-0.077}$ & --- & --- & --- & --- & $1.86^{+0.097}_{-0.068}$&$1.09^{+0.098}_{-0.086}$&$103\pm4$& $1.49^{+0.104}_{-0.101}$&$300$ (fixed)&$<0.11$ &$0.03^{+0.019}_{-0.024}$ & $1.35^{+0.104}_{-0.136}$& 217/145\\
    3  & NGC\,4748     & $1.32^{+0.102}_{-0.098}$ & --- & --- & --- & --- &$2.12^{+0.073}_{-0.088}$&$2.76^{+0.179}_{-0.175}$& $198^{+23}_{-17}$ & $0.54^{+0.105}_{-0.009}$& $>146.98$& $2.60^{+0.645}_{-0.612}$ &  $0.86^{+0.055}_{-0.053}$ & $0.41^{+0.026}_{-0.025}$ & 403/262 \\
    4  & Mrk\,335      & $0.64^{+0.225}_{-0.143}$ & $0.041^{+0.236}_{-0.001}$ & $7.92^{+14.111}_{-4.957}$ & $1.71\pm0.685$ & $0.99^{+0.010}_{-0.015}$ & $1.64^{+0.388}_{-0.467}$ & $1.65^{+0.805}_{-0.860}$& $201^{+77}_{-76}$ & $1.54^{+2.510}_{-1.463}$ &$89.31^{+78.834}_{-45.929}$ & $2.15^{+1.169}_{-1.935}$ &  $1.17^{+0.187}_{-0.181}$ & $1.385^{+0.253}_{-0.243}$ & 86/81 \\
    5  & Mrk\,509      & $0.91^{+0.038}_{-0.036}$ & $<0.43$ & --- & --- & --- &$1.82\pm0.043$&$15.01^{+0.481}_{-0.476}$& $126\pm8$ & $1.63^{+0.258}_{-0.270}$ & $112.11^{+81.478}_{-49.619}$ & $2.04^{+0.653}_{-0.624}$ & $5.49^{+0.149}_{-0.126}$ &$14.50^{+0.375}_{-0.320}$& 373.70/331 \\
    6  & NGC\,4593     & $1.06^{+0.038}_{-0.037}$ & $0.82^{+0.387}_{-0.338}$& --- & --- & --- &$2.04^{+0.065}_{-0.064}$&$9.27^{+0.621}_{-0.545}$& $75\pm6$ & $0.64^{+0.032}_{-0.023}$ & $72.90^{+156.7}_{-28.22}$& $2.74^{+0.677}_{-0.944}$ & $2.66^{+0.077}_{-0.074}$ & $0.48^{+0.014}_{-0.013}$& 382.43/356 \\
    7  & NGC\,5548     & $0.99^{+0.098}_{-0.088}$ & $5.96^{+1.612}_{-1.502}$ & --- & --- & --- &$1.67^{+0.149}_{-0.099}$&$2.56^{+0.478}_{-0.397}$&$64\pm7$&$6.24^{+5.577}_{-4.357}$&$61.78^{+48.799}_{-24.298}$& $1.28^{+0.497}_{-0.882}$ & $1.24^{+0.128}_{-0.115}$ & $0.83^{+0.062}_{-0.061}$ & 201/156\\
    8  & NGC\,3516     & $1.03^{+0.090}_{-0.080}$ & $13.31^{+2.474}_{-1.997}$ & --- & --- & ---- & $1.68^{+0.141}_{-0.113}$ & $3.37^{+0.293}_{-0.172}$ & $81^{+6}_{-8}$ & $96.48^{+3.296}_{-4.518}$ & $16.46^{+20.090}_{-8.863}$& $1.19^{+0.162}_{-0.106}$& $1.66^{+0.105}_{-0.116}$ & $0.28\pm 0.019$ & 133.43/129 \\
    9 & IC\,4329A     & $1.04^{+0.039}_{-0.037}$ & $1.59^{+0.867}_{-0.462}$ & $0.67^{+0.913}_{-0.402}$ & $0.38^{+0.526}_{-0.069}$ & $0.78^{+0.057}_{-0.132}$ & $1.87^{+0.065}_{-0.064}$& $36.24^{+4.214}_{-3.841}$& $361^{+57}_{-38}$ & $5.45^{+4.048}_{-2.683}$ & $161.84^{+303}_{-119}$ &  $2.48^{+1.963}_{-1.803}$ & $12.20^{+0.334}_{-0.371}$ & $7.089^{+0.168}_{-0.175}$ & 437/416 \\
    10 & NGC\,1566     & $0.95^{+0.059}_{-0.055}$ & $<0.17$ & --- & --- & --- &$1.86^{+0.045}_{-0.046}$&$9.317^{+0.418}_{-0.409}$& $347^{+46}_{-41}$&$0.74^{+0.147}_{-0.151}$&$>105.76$ & $3.09^{+0.783}_{-1.092}$&$3.35^{+0.118}_{-0.093}$&$0.18\pm0.006$ & 290/284 \\
    11 & NGC\,6814     & $1.17^{+0.042}_{-0.040}$ & $0.13^{+0.189}_{-0.126}$ & --- & --- & --- &$1.77^{+0.089}_{-0.058}$&$9.46^{+9.836}_{-6.400}$& $338\pm17$& $1.25^{+0.130}_{-0.176}$&$150.90^{+47.258}_{-27.748}$ &$52.20^{+1.126}_{-0.671}$ & $4.02^{+0.085}_{-0.079}$ & $0.24\pm0.005$ & 623/476 \\
    12 & NGC\,4151     & $1.22^{+0.067}_{-0.062}$ & $0.73^{+0.549}_{-0.674}$ & $20.67^{+1.847}_{-2.675}$ & $0.43^{+0.563}_{-0.446}$&$0.91^{+0.024}_{-0.028}$&$1.82^{+0.545}_{-0.519}$&$27.75^{+8.898}_{-14.409}$&$115^{+43}_{-21}$ &$4.39^{+9.608}_{-3.119}$&$81.13^{+29.788}_{-37.498}$ & $10.33^{+6.495}_{-2.806}$ & $13.391^{+2.596}_{-3.474}$ & $0.22^{+0.064}_{-0.016}$ & 203/200\\
    \bottomrule
  \end{tabular}%
  }
  \vspace{4pt}\\
  \begin{minipage}{0.97\linewidth}
    \footnotesize
    \textit{Notes.} $F_{2-10}$ is the unabsorbed (intrinsic) 2--10\,keV flux in units of
    $10^{-11}$\,erg\,cm$^{-2}$\,s$^{-1}$.
    $\log \nH^{\rm int}$ upper limits denote cases where the intrinsic column is
    not significantly detected above the Galactic column.
  \end{minipage}
\end{table*}

%% file: tab_comptonization.tex
\begin{table*}
  \centering
  \caption{X-ray spectral parameters from joint AstroSat SXT+LAXPC fitting with the Comptonization model \textsc{const\,$\times$\,TBabs\,$\times$\,zTBabs\,$\times$\,zxipcf\,$\times\,$(bbody+nthcomp)}.
  Columns:
  (2) Source;
  (3) Cross-normalisation constant ($C_{\rm SXT/LAXPC}$);
  (4) Intrinsic column density ($\log \nH^{\rm int}$~cm$^{-2}$);
  (5) Partial covering ionised absorber column density $(10^{22}\,\text{cm}^{-2})$;
  (6) Ionization parameter $(\text{log}_{10}{\xi}~\text{erg}\,\text{cm}\,\text{s}^{-1})$;
  (7) Covering Fraction (CF);
  (8) Soft excess blackbody temperature ($kT_{\rm bb}$~eV);
  (9) Blackbody normalization ($N_{bb}~10^{-4}$);
  (10) Photon index of the Comptonized continuum ($\Gamma$);
  (11) Electron temperature of the Comptonizing corona ($kT_{\rm e}$~keV);
  (12) Normalization of the Comptonized component ($N_{\rm nthcomp}$~$10^{-3}$\,photons\,keV$^{-1}$\,cm$^{-2}$\,s$^{-1}$ at 1 keV);
  (13) Unabsorbed 2--10\,keV flux ($10^{-11}$\,erg\,cm$^{-2}$\,s$^{-1}$);
  (14) Intrinsic X-ray (2--10\,keV) luminosity ($L_{2-10}$;
  (15) $\chi^2$/dof; 
  All errors at $90\%$ confidence. A `---' denotes non-detection or an unconstrained parameter.}
  \label{tab:comptonization}
  \small
  \renewcommand{\arraystretch}{2.1}
  \resizebox{\linewidth}{!}{%
  \begin{tabular}{%
    lcccccccccccccc}
    \toprule
    \textbf{Sl.\,no} &
    \textbf{Source} &
    $\boldsymbol{C_{\rm SXT/LAXPC}}$ &
    $\boldsymbol{\nH^{\rm int}}$ &
    $\boldsymbol{\nH^{\rm W}}$ &
    $\boldsymbol{\text{log}\xi}$ &
    $\boldsymbol{\text{CF}}$ &
    $\boldsymbol{kT_{\rm bb}}$ &
    $\boldsymbol{N_{bb}}$ &
    $\boldsymbol{\Gamma}$ &
    $\boldsymbol{kT_{\rm e}}$ &
    $\boldsymbol{N_{\rm nthcomp}}$ &
    $\boldsymbol{F_{2-10}}$ &
    $L_{(2--10)}$&
    $\boldsymbol{\chi^2/}$dof \\
    &&&($10^{21}\,\text{cm}^{-2}$)&$(10^{22}\,\text{cm}^{-2})$&&& eV &($10^{-4}$)&&keV&($10^{-3}$)&$10^{-11}$&($10^{43}\,\text{erg}\,\text{s}^{-1})$&\\
    \midrule
    1  & Mrk\,110      & $0.97^{+0.045}_{-0.043}$ & $<0.06$ & --- & --- & --- & $175^{+10}_{-7}$ & $1.68\pm0.129$ & $1.60^{+0.023}_{-0.030}$ & $24^{+61}_{-16}$ & $7.49^{+0.393}_{-0.409}$ & $3.96\pm0.113$ & $11.32^{+0.311}_{-0.364}$& 474/286 \\
    2  & RE\,J1034+396 & $1.32^{+0.128}_{-0.077}$ & --- & --- & --- & --- & $102\pm4$ & $1.55^{+0.101}_{-0.095}$ & $1.86^{+0.083}_{-0.080}$ & $100$ (fixed) & $1.12^{+0.083}_{-0.079}$ & $0.33^{+0.029}_{-0.028}$ & $1.36^{+0.118}_{-0.113}$ & 217/147 \\
    3  & NGC\,4748     & $1.32^{+0.102}_{-0.098}$ & --- & --- & --- & --- & $171^{+7}_{-3}$ & $1.08\pm0.052$ & $1.61^{+0.047}_{-0.049}$ & $22^{+86}_{-14}$ & $1.80^{+0.155}_{-0.150}$ & $0.93^{+0.062}_{-0.043}$ & $0.44^{+0.274}_{-0.202}$ & 466/263 \\
    4  & Mrk\,335      & $0.65^{+0.226}_{-0.148}$ & $0.210^{+3.722}_{-0.176}$ & $14.117^{+6.087}_{-2.887}$ & $1.90^{+0.022}_{-0.567}$ & $0.98^{+0.005}_{-0.042}$ & $248^{+23}_{-41}$ & $3.977^{+2.649}_{-2.492}$ & $1.38^{+0.189}_{-0.297}$ & $27^{+122}_{-14}$ & $0.86^{+0.377}_{-0.413}$ & $0.95^{+0.050}_{-0.252}$ & $1.45^{+0.978}_{-0.404}$ & 91/82 \\
    5  & Mrk\,509      & $0.90^{+0.033}_{-0.044}$ & $<0.04$ & --- & --- & --- & $122^{+3}_{-6}$ & $1.98^{+0.127}_{-0.136}$ & $1.73^{+0.031}_{-0.039}$ & $>17.14$ & $13.969^{+0.479}_{-0.194}$ & $5.589^{+0.121}_{-0.103}$ & $15.205^{+0.265}_{-0.257}$ & 461/332 \\
    6  & NGC\,5548     & $0.99^{+0.063}_{-0.024}$ & $4.91^{+1.340}_{-1.342}$ & --- & --- & --- & $54^{+8}_{-3}$ & $10.93^{+8.345}_{-7.326}$ & $1.52^{+0.058}_{-0.096}$ & $49^{+86}_{-28}$ & $2.17^{+0.257}_{-0.277}$ & $1.25^{+1.343}_{-1.156}$ & $0.82^{+0.085}_{-0.076}$ & 212/157 \\
    7  & NGC\,4593     & $1.09^{+0.048}_{-0.043}$ & $<0.05$ & --- & --- & --- & $72^{+4}_{-6}$ & $3.09^{+0.252}_{-0.271}$ & $1.81^{+0.024}_{-0.012}$ & $>19.51$ & $7.61^{+0.146}_{-0.143}$ & $2.66^{+0.072}_{-0.068}$ & $0.48^{+0.017}_{-0.005}$ & 449/357 \\
    8  & NGC\,3516     & $1.03^{+0.090}_{-0.080}$ & $13.31^{+2.474}_{-1.997}$ & --- & --- & ---- & $77\pm1$ & $270.08^{+1.017}_{-1.089}$ & $1.69^{+0.009}_{-0.007}$ & $>18.43$ & $3.93^{+0.012}_{-0.025}$ & $1.61^{+0.102}_{-0.145}$ & $0.27^{+0.025}_{-0.016}$ & 150.90/130 \\
    9 & IC\,4329A     & $1.04^{+0.029}_{-0.036}$ & $<0.38$ & $0.72^{+0.651}_{-0.438}$ & $<0.56$ & $0.72^{+0.043}_{-0.169}$ & $361^{+37}_{-31}$ & $5.20^{+2.449}_{-1.646}$ & $1.79^{+0.065}_{-0.019}$ & $>106$ & $16.969^{+2.783}_{-2.969}$ & $11.11^{+0.227}_{-0.267}$ & $6.39^{+0.187}_{-0.118}$ & 440/417 \\
    10 & NGC\,1566     & $0.85^{+0.042}_{-0.038}$ & $<0.03$ & --- & --- & --- & $160^{+12}_{-14}$ & $1.11^{+1.673}_{-1.945}$ & $1.75\pm0.031$ & $>18.58$ & $9.34^{+0.576}_{-0.539}$ & $3.74^{+0.140}_{-0.102}$ & $0.21^{+0.067}_{-0.065}$ & 367/286 \\
    11 & NGC\,6814     & $1.09^{+0.036}_{-0.032}$ & $<0.02$ & --- & --- & --- & $238^{+6}_{-7}$ & $1.84^{+0.087}_{-0.104}$ & $1.63\pm0.021$ & $25.651^{+45.306}_{-9.031}$ & $7.41^{+0.368}_{-0.301}$ & $4.26^{+0.083}_{-0.081}$ & $0.25^{+0.004}_{-0.005}$ & 831/477 \\
    12 & NGC\,4151     & $1.23^{+0.067}_{-0.062}$ & $0.87^{+0.864}_{-0.749}$ & $45.78^{+5.717}_{-12.036}$ & $1.58^{+0.364}_{-0.253}$ & $0.96^{+0.006}_{-0.019}$ & $98^{+19}_{-12}$ & $21.12^{+38.51}_{-15.24}$ & $1.93^{+0.058}_{-0.139}$ & $17.50^{+11.624}_{-3.893}$ & $65.21^{+14.074}_{-24.689}$ & $18.81^{+2.217}_{-3.844}$ & $0.45^{+0.049}_{-0.094}$& 235.91/201\\
    
    \bottomrule
  \end{tabular}%
  }
  \vspace{4pt}\\
  \begin{minipage}{0.97\linewidth}
    \footnotesize
    \textit{Notes.} $F_{2-10}$ is the unabsorbed (intrinsic) 2--10\,keV flux in units of
    $10^{-11}$\,erg\,cm$^{-2}$\,s$^{-1}$.
    $\log \nH^{\rm int}$ upper limits denote cases where the intrinsic column is
    not significantly detected above the Galactic column.
    \end{minipage}
\end{table*}

%% file: Ledd_Lbol.tex
\begin{table*}
\centering
\caption{Black hole mass, Eddington luminosity, and intrinsic (2--10\,keV) luminosity,
bolometric luminosity, and Eddington ratio under each of the three continuum models
(Tables~\ref{tab:baseline}--\ref{tab:comptonization}). $L_{\rm Edd}=1.26\times10^{38}\,(M_{\rm BH}/{\rm M}_\odot)\,{\rm erg\,s^{-1}}$;
$L=20\,L_{2-10}$ \citep{Vasudevan2007}; $\lambda_{\rm Edd}=L/L_{\rm Edd}$.
Uncertainties on $L_{2-10}$ are as quoted in Tables~\ref{tab:baseline}--\ref{tab:comptonization};
$\lambda_{\rm Edd}$ additionally propagates the mass uncertainty.}
\label{tab:lum_all_models}
\small
\renewcommand{\arraystretch}{2.1}
\resizebox{\linewidth}{!}{%
\begin{tabular}{l c c ccc ccc cccc}
\toprule
\multirow{2}{*}{Source} & \multirow{2}{*}{\shortstack{$M_{\rm BH}$\\($10^{6}\,\msun$)}} &
\multirow{2}{*}{\shortstack{$L_{\rm Edd}$\\($10^{44}$)}} &
\multicolumn{3}{c}{Baseline} & \multicolumn{3}{c}{Reflection} & \multicolumn{3}{c}{Comptonization} & \multirow{2}{*}{Mass Reference} \\
\cmidrule(lr){4-6} \cmidrule(lr){7-9} \cmidrule(lr){10-12}
 & & & $L_{2-10}$ & $L$ & $\lambda_{\rm Edd}$ & $L_{2-10}$ & $L$ & $\lambda_{\rm Edd}$ & $L_{2-10}$ & $L$ & $\lambda_{\rm Edd}$ \\
 & & & ($10^{43}$) & ($10^{44}$) & & ($10^{43}$) & ($10^{44}$) & & ($10^{43}$) & ($10^{44}$) & \\
\midrule
Mrk 110 & $25.10^{+6.10}_{-6.10}$ & $31.63^{+7.69}_{-7.69}$ & $10.97^{+0.39}_{-0.04}$ & $21.94^{+0.78}_{-0.08}$ & $0.703^{+0.224}_{-0.137}$ & $9.87^{+0.58}_{-0.41}$ & $19.74^{+1.16}_{-0.82}$ & $0.628^{+0.204}_{-0.125}$ & $11.32^{+0.31}_{-0.36}$ & $22.64^{+0.62}_{-0.72}$ & $0.715^{+0.227}_{-0.140}$ & \citet{Peterson2004} \\
RE J1034+396 & $3.40^{+0.60}_{-0.60}$ & $4.28^{+0.76}_{-0.76}$ & $1.36^{+0.12}_{-0.12}$ & $2.72^{+0.24}_{-0.23}$ & $0.636^{+0.148}_{-0.108}$ & $1.35^{+0.10}_{-0.14}$ & $2.70^{+0.21}_{-0.27}$ & $0.625^{+0.146}_{-0.107}$ & $1.36^{+0.12}_{-0.11}$ & $2.72^{+0.24}_{-0.22}$ & $0.636^{+0.148}_{-0.107}$ & \citet{Chaudhury2018} \\
NGC 4748 & $2.57^{+0.69}_{-0.60}$ & $3.24^{+0.87}_{-0.76}$ & $0.43^{+0.03}_{-0.03}$ & $0.86^{+0.05}_{-0.05}$ & $0.265^{+0.083}_{-0.057}$ & $0.41^{+0.03}_{-0.03}$ & $0.82^{+0.05}_{-0.05}$ & $0.253^{+0.080}_{-0.054}$ & $0.44^{+0.27}_{-0.20}$ & $0.89^{+0.54}_{-0.39}$ & $0.279^{+0.194}_{-0.132}$ & \citet{Bentz2009} \\
Mrk 335 & $14.20^{+3.70}_{-3.70}$ & $17.89^{+4.66}_{-4.66}$ & $1.45^{+0.98}_{-0.40}$ & $2.91^{+1.94}_{-0.80}$ & $0.176^{+0.123}_{-0.066}$ & $1.39^{+0.25}_{-0.24}$ & $2.77^{+0.50}_{-0.48}$ & $0.155^{+0.063}_{-0.040}$ & $1.76^{+0.54}_{-0.43}$ & $3.52^{+1.07}_{-0.85}$ & $0.200^{+0.095}_{-0.062}$ & \citet{Peterson2004} \\
Mrk 509 & $143.00^{+12.00}_{-12.00}$ & $180.18^{+15.12}_{-15.12}$ & $15.20^{+0.15}_{-0.15}$ & $30.40^{+0.31}_{-0.30}$ & $0.169^{+0.015}_{-0.013}$ & $14.50^{+0.38}_{-0.32}$ & $29.00^{+0.74}_{-0.63}$ & $0.161^{+0.015}_{-0.013}$ & $15.21^{+0.27}_{-0.26}$ & $30.41^{+0.53}_{-0.51}$ & $0.169^{+0.016}_{-0.013}$ & \citet{Peterson2004} \\
NGC 4593 & $9.80^{+2.10}_{-2.10}$ & $12.35^{+2.65}_{-2.65}$ & $0.49^{+0.01}_{-0.01}$ & $0.98^{+0.03}_{-0.02}$ & $0.079^{+0.022}_{-0.014}$ & $0.48^{+0.01}_{-0.01}$ & $0.96^{+0.03}_{-0.03}$ & $0.078^{+0.021}_{-0.014}$ & $0.48^{+0.02}_{-0.01}$ & $0.96^{+0.03}_{-0.01}$ & $0.079^{+0.021}_{-0.014}$ & \citet{Denney2006} \\
NGC 5548 & $67.10^{+2.60}_{-2.60}$ & $84.55^{+3.28}_{-3.28}$ & $0.83^{+0.06}_{-0.06}$ & $1.66^{+0.11}_{-0.12}$ & $0.020^{+0.002}_{-0.002}$ & $0.83^{+0.06}_{-0.06}$ & $1.66^{+0.12}_{-0.12}$ & $0.020^{+0.002}_{-0.002}$ & $0.82^{+0.09}_{-0.08}$ & $1.64^{+0.17}_{-0.15}$ & $0.019^{+0.002}_{-0.002}$ & \citet{Peterson2004} \\
NGC 3516 & $42.70^{+14.60}_{-14.60}$ & $53.80^{+18.40}_{-18.40}$ & $0.27^{+0.02}_{-0.02}$ & $0.54^{+0.04}_{-0.04}$ & $0.010^{+0.005}_{-0.003}$ & $0.22^{+0.06}_{-0.02}$ & $0.44^{+0.13}_{-0.03}$ & $0.009^{+0.005}_{-0.003}$ & $0.27^{+0.03}_{-0.02}$ & $0.54^{+0.05}_{-0.03}$ & $0.010^{+0.005}_{-0.003}$ & \citet{Peterson2004} \\
IC 4329A & $68.00^{+1.20}_{-1.10}$ & $85.68^{+1.51}_{-1.39}$ & $6.78^{+0.13}_{-0.15}$ & $13.56^{+0.27}_{-0.31}$ & $0.158^{+0.004}_{-0.004}$ & $7.09^{+0.17}_{-0.17}$ & $14.18^{+0.33}_{-0.35}$ & $0.165^{+0.005}_{-0.005}$ & $6.39^{+0.19}_{-0.12}$ & $12.78^{+0.37}_{-0.23}$ & $0.149^{+0.005}_{-0.004}$ & \citet{Bentz2023} \\
NGC 1566 & $6.83^{+0.30}_{-0.30}$ & $8.61^{+0.38}_{-0.38}$ & $0.19^{+0.07}_{-0.07}$ & $0.38^{+0.14}_{-0.14}$ & $0.044^{+0.016}_{-0.016}$ & $0.18^{+0.01}_{-0.01}$ & $0.36^{+0.01}_{-0.01}$ & $0.042^{+0.002}_{-0.002}$ & $0.21^{+0.07}_{-0.07}$ & $0.42^{+0.13}_{-0.13}$ & $0.049^{+0.016}_{-0.015}$ & \citet{Combes2019} \\
NGC 6814 & $18.50^{+3.50}_{-3.50}$ & $23.31^{+4.41}_{-4.41}$ & $0.25^{+0.01}_{-0.01}$ & $0.50^{+0.01}_{-0.01}$ & $0.021^{+0.005}_{-0.003}$ & $0.24^{+0.01}_{-0.01}$ & $0.48^{+0.01}_{-0.01}$ & $0.021^{+0.005}_{-0.003}$ & $0.25^{+0.00}_{-0.01}$ & $0.50^{+0.01}_{-0.01}$ & $0.021^{+0.005}_{-0.003}$ & \citet{Bentz2009} \\
NGC 4151 & $45.70^{+5.00}_{-5.00}$ & $57.58^{+6.30}_{-6.30}$ & $0.47^{+0.06}_{-0.09}$ & $0.94^{+0.12}_{-0.18}$ & $0.016^{+0.003}_{-0.003}$ & $0.22^{+0.06}_{-0.02}$ & $0.44^{+0.13}_{-0.03}$ & $0.008^{+0.002}_{-0.001}$ & $0.45^{+0.05}_{-0.09}$ & $0.90^{+0.10}_{-0.19}$ & $0.015^{+0.003}_{-0.003}$ & \citet{Bentz2006} \\

\bottomrule
\end{tabular}%
}
\vspace{4pt}\\
\begin{minipage}{0.97\linewidth}
\footnotesize
\textit{Notes.} $L_{2-10}$: intrinsic, unabsorbed 2--10\,keV luminosity ($10^{43}\,{\rm erg\,s^{-1}}$).
$L$, $L_{\rm Edd}$: bolometric and Eddington luminosities ($10^{44}\,{\rm erg\,s^{-1}}$).
\end{minipage}
\end{table*}

%% file: tab_corona.tex
\begin{table}
\centering
\caption{Coronal electron temperature and optical depth derived from the Comptonization-model fits (Table~\ref{tab:comptonization}) via the \citep{Zdziarski1996} relation (Section~\ref{sec:coronal_prop}). RE\,J1034+396 is excluded ($kT_{\rm e}$ fixed, not a free parameter).}
\label{tab:corona}
\small
\begin{tabular}{l c c}
\toprule
Source & $kT_{\rm e}$ (keV) & $\tau$ \\
\midrule
Mrk\,110  & $24.0^{+61.0}_{-16.0}$ & $4.08^{+1.94}_{-1.96}$ \\
NGC\,4748 & $22.0^{+86.0}_{-14.0}$ & $4.22^{+1.88}_{-2.42}$ \\
Mrk\,335  & $27.0^{+122.0}_{-14.0}$ & $5.03^{+3.31}_{-2.79}$ \\
Mrk\,509  & $>17.1$ & $<4.42$ \\
NGC\,4593 & $>19.5$ & $<3.76$ \\
NGC\,5548 & $49.0^{+86.0}_{-28.0}$ & $2.87^{+1.21}_{-1.17}$ \\
NGC\,3516 & $>18.4$ & $<4.41$ \\
IC\,4329A & $>106.0$ & $<1.16$ \\
NGC\,1566 & $>18.6$ & $<4.12$ \\
NGC\,6814 & $25.7^{+45.3}_{-9.0}$ & $3.78^{+0.77}_{-1.52}$ \\
NGC\,4151 & $17.5^{+11.6}_{-3.9}$ & $3.61^{+0.50}_{-0.71}$ \\
\bottomrule
\end{tabular}
\end{table}